\documentclass[letterpaper]{article}

\usepackage[T1]{fontenc}
\usepackage[utf8]{inputenc}
\usepackage[english]{babel}
\usepackage{geometry}
\usepackage{setspace}
\usepackage[style = chem-acs]{biblatex}
\usepackage{graphicx}
\usepackage{float}
\newfloat{scheme}{htbp}{los}
\floatname{scheme}{Scheme}
\newfloat{graph}{htbp}{loh}
\floatname{graph}{Graph}
\newfloat{chart}{htbp}{loc}
\floatname{chart}{Chart}

\usepackage{amsmath,amsfonts,amssymb}
\usepackage{braket}
\usepackage{verbatim}
\usepackage{subfigure}
\usepackage{longtable}
\usepackage{tabularx}
\usepackage{dcolumn}
\usepackage{bm}
\usepackage{comment}
\usepackage{booktabs}
\usepackage{makecell}
\usepackage{siunitx}
\usepackage{xcolor}
\usepackage{hyperref}

\newcommand{\bs}[1]{\boldsymbol{#1}}
\newcommand{\dd}{\mathrm{d}}

\usepackage{authblk}

\author[1]{Stefano Paolo Villani}
\author[1,2]{Yu Jin}
\author[3]{Victor Wen-zhe Yu}
\author[1,3,4]{Giulia Galli\thanks{Corresponding author: gagalli@uchicago.edu}}
\affil[1]{Pritzker School of Molecular Engineering, University of Chicago, Chicago, Illinois 60637, USA}
\affil[2]{Initiative for Computational Catalysis, Flatiron Institute, New York, New York 10010, USA}
\affil[3]{Materials Science Division, Argonne National Laboratory, Lemont, Illinois 60439, USA}
\affil[4]{Department of Chemistry, University of Chicago, Chicago, Illinois 60637, USA}

\title{Large-scale calculations of non-adiabatic couplings from time-dependent density functional theory and the Bethe-Salpeter equation}
\date{}

\begin{document}
\maketitle

\begin{abstract}
Non-adiabatic couplings (NACs) between electronic states govern ultrafast photochemistry, charge and energy transfer, and internal conversion processes. Their accurate description in extended systems, however, remains challenging. We present here an efficient implementation of NAC vectors within the linear-response time-dependent density functional theory and the $G_0W_0$ Bethe-Salpeter equation frameworks implemented in the WEST code, including spin-flip excitations and hybrid functionals. We verify our implementation for several systems, ranging from prototypical molecules to solids, showing excellent scaling for the calculation of NAC vectors in a thousand-atom supercell, thanks to parallelization strategies and GPU acceleration schemes implemented in WEST. We also present results for internal conversion rates in spin defects computed including the contributions of all phonon modes. The efficient calculation of NAC vectors, together with that of excited-state energies and forces, opens the way to \textit{ab initio} non-adiabatic molecular dynamics for heterogeneous solids in large supercells.
\end{abstract}

\section{Introduction}
Modeling excited-state properties from first principles provides essential insight and guidance for the development of novel technologies, with applications ranging from quantum information~\cite{fang2026towards,li2026computation,galli2026strategies}, to photocatalysis~\cite{lin2024density,you2021first}, energy conversion and storage~\cite{ping2013electronic,ma2014predicting}, and optoelectronics~\cite{filip2024halide,jin2024self}. Many excited-state phenomena are governed by non-adiabatic processes that affect a variety of molecular and material properties, including structural transformations~\cite{suzuki2012time,fielding2018using,centurion2022ultrafast} and energy transport in molecular assemblies and at interfaces~\cite{giannini2022exciton,ivanovic2025transiently}, internal conversion between excited states of spin defects~\cite{villani2026first}, non-radiative carrier capture in semiconductors~\cite{alkauskas2014first}, and phonon-mediated polaron and exciton relaxation in extended and heterogeneous systems~\cite{liu2022non,zheng2023ab}.

The characterization of non-adiabatic processes is an active research area and several frameworks have been proposed for their theoretical treatment~\cite{curchod2018ab,prezhdo2021modeling,cigrang2025roadmap,muller2025machine,sangiogo2025nonadiabatic,li2026efficient,xie2026time}. A key quantity governing non-adiabatic processes is the coupling vector $\textbf{d}_{IJ}$ between many-body electronic states $|\Psi_I\rangle$ and $|\Psi_J\rangle$ and the first order derivative with respect to nuclear coordinates~\cite{baer2006beyond}, namely:
\begin{equation}
    \label{eq:def_NAC_vector}
    \mathbf{d}_{IJ} = \langle \Psi_I| \nabla_{\bs{R}} \Psi_J \rangle\,,
\end{equation}
with $\bs{R}$
being a $3\times N_\mathrm{at}$ vector containing the position of all the $N_\mathrm{at}$ atoms of the system. The non-adiabatic coupling (NAC) vectors defined in Eq. (\ref{eq:def_NAC_vector}) enter explicitly the coupled electron–nuclear equations of motion that determine the molecular dynamics of molecules and solids beyond the Born–Oppenheimer (BO) approximation~\cite{baer2006beyond,curchod2018ab}, and play a key role when electronic states are separated by small energy differences or intersect, i.e., near conical intersections~\cite{domcke2012role,domcke2011conical,matsika2021electronic}.

The first-principles treatment of NAC is challenging because the accurate description of the many-body electronic states and of their wavefunction derivatives requires advanced electronic-structure approaches, especially in proximity of conical intersections, where electronic correlation effects may become substantial~\cite{matsika2021electronic}. While calculations of NAC vectors using multi-reference and coupled-cluster theories have appeared in the literature~\cite{matsika2011nonadiabatic,fdez2016analytical,park2017analytical,matsika2021electronic}, they have so far been limited to small molecules with few atoms, due to their high computational cost. An optimal balance between accuracy and efficiency is offered by analytical formulations of NAC vectors within time-dependent density-functional theory (TDDFT) in its linear-response (LR) formulation~\cite{li2014first}, an approach recently applied to periodic systems~\cite{zhang2018first}.

In this work, we extend the TDDFT analytical formulation of NAC vectors to many-body perturbation theory, specifically to the $G_0W_0$ Bethe-Salpeter equation (BSE) framework~\cite{rocca2010ab}, and we present an efficient implementation in the WEST code~\cite{yu2026west}, for molecules and for periodic supercells with hundreds of atoms. WEST~\cite{yu2026west} is an open-source plane-wave pseudopotential code for large-scale excited-state calculations. The code features several advanced electronic-structure methods implemented within density-matrix perturbation theory (DMPT) and without the explicit computation of empty electronic states. The code utilizes a hierarchical parallelization strategy and GPU acceleration techniques, which result in a good strong scaling to thousands of GPUs, enabling accurate excited-state simulations of systems with thousands of atoms.

The rest of the manuscript is organized as follows: in section 2, after summarizing the key role of NAC vectors in the description of non-adiabatic processes, we present our strategy for the calculation of these vectors within the (spin-flip) LR-TDDFT and BSE frameworks, based on the generalization of the extended Lagrangian formalism adopted for the calculation of excited-state forces in TDDFT ~\cite{jin2023excited} and using the BSE ~\cite{jin2026analytical}. In section 3, we present our results for molecules and periodic systems, discussing accuracy, efficiency, and scaling of our calculations on GPUs. Finally, we summarize our work and discuss future applications in section 4.

\section{Theoretical background}
Before deriving an analytical expression for the NAC vectors used in our calculations, we remind the reader how these vectors enter the time-dependent Schr\"odinger equation for a system of interacting electrons and nuclei, written below, and why the NAC vectors are key to describe a variety of excited-state processes:
\begin{equation}
    \mathrm{i}\hbar\frac{\partial}{\partial t}|\Phi(\mathbf{r},\mathbf{R},t)\rangle=\left[\hat{T}_{\mathrm{n}}+\hat{H}_{\mathrm{el}}(\mathbf{r};\mathbf{R})\right]|\Phi(\mathbf{r},\mathbf{R},t)\rangle \,.
\end{equation}
Here $|\Phi(\mathbf{r},\mathbf{R},t)\rangle$ is the total electron-nuclear wave function, $\mathbf{r}$ and $\mathbf{R}$ collectively denote the electronic and nuclear coordinates, respectively, $\hat{T}_{\mathrm{n}}$
is the nuclear kinetic energy operator, and $\hat{H}_{\mathrm{el}}$ is the electronic Hamiltonian at fixed nuclear coordinates. The adiabatic electronic states are obtained at each nuclear configuration from:
\begin{equation}
    \label{eq:def_Hel}
    \hat{H}_{\mathrm{el}}(\mathbf{r};\mathbf{R})|\Psi_I(\mathbf{r};\mathbf{R})\rangle=E_I(\mathbf{R})|\Psi_I(\mathbf{r};\mathbf{R})\rangle.
\end{equation}
By expanding the total electron-nuclear wavefunction in the adiabatic electronic basis $|\Phi(\mathbf{r},\mathbf{R},t)\rangle=\sum_I\chi_I(\mathbf{R},t)|\Psi_I(\mathbf{r};\mathbf{R})\rangle$, we obtain a set of coupled differential equations for the nuclear wavefunctions $\{\chi_I(\mathbf{R},t)\}$, namely
\begin{equation}
\begin{aligned}
    \label{eq:def_TDSE}
    \mathrm{i}\hbar\frac{\partial\chi_I}{\partial t} &=
    \left[\hat{T}_{\mathrm{n}}+E_I(\mathbf{R})\right]\chi_I - \sum_{J,{A}}\frac{\hbar^2}{2M_{A}}\left[2\mathbf{d}_{IJ}^{{A}}\cdot\nabla_{\mathbf{R}_{A}}+\tau_{IJ}^{{A}}\right]\chi_J,
\end{aligned}
\end{equation}
where
\begin{equation}
    \mathbf{d}_{IJ}^{{A}}=\langle\Psi_I|\nabla_{\mathbf{R}_{A}}\Psi_J\rangle
\end{equation}
is the component relative to atom ${A}$ (of mass $M_A$) of the NAC vector defined in Eq.~(\ref{eq:def_NAC_vector}), and
\begin{align}
    \tau_{IJ}^{{A}}
    &=\langle\Psi_I|\nabla_{\mathbf{R}_{A}}^2\Psi_J\rangle \\
    &\simeq \sum_K\mathbf{d}_{IK}^{A}\cdot\mathbf{d}_{KJ}^{A}+\nabla_{\mathbf{R}_{A}}\cdot\mathbf{d}_{IJ}^{{A}}
\end{align}
is the corresponding second-order derivative coupling. Differentiating the electronic eigenvalue equation [Eq. (\ref{eq:def_Hel})] with respect to the nuclear coordinates yields the following expression for the NAC vector in Eq. (\ref{eq:def_NAC_vector}):
\begin{align}
    \label{eq:dIJ_elph}
    \mathbf{d}_{IJ}
    % &= \langle\Psi_I|\nabla_{\mathbf{R}}\Psi_J\rangle \\
    &= \frac{\langle\Psi_I|\nabla_{\mathbf{R}}H_{\mathrm{el}}|\Psi_J\rangle}{E_J-E_I}.
\end{align}
Eq. (\ref{eq:dIJ_elph}) clearly shows that when two adiabatic potential energy surfaces approach each other, the coupling becomes increasingly large and diverges in the vicinity of conical intersections, where two adiabatic electronic states become degenerate.

As well known, solving the time-dependent Schr\"odinger equation [Eq. (\ref{eq:def_TDSE})] is a formidable challenge and therefore several approximations have been proposed, notably hybrid quantum-classical approaches where the nuclei are described by classical dynamics~\cite{tully1998mixed,curchod2013trajectory,crespo2018recent}. Given a nuclear trajectory $\mathbf{R}(t)$, by expanding the electronic wavefunction in the adiabatic electronic basis as
\begin{equation}
    |\Psi(t)\rangle=\sum_I c_I(t)|\Psi_I(\mathbf{R}(t))\rangle \,,
\end{equation}
we obtain a set of coupled differential equations for the expansion coefficients $\{c_I(t)\}$:
\begin{equation}
    \label{eq:quantum_classical_NAMD}
    \dot{c}_I(t)=-\frac{\mathrm{i}}{\hbar}E_I[\mathbf{R}(t)]c_I(t)-\sum_Jc_J(t)\dot{\mathbf{R}}(t)\cdot\mathbf{d}_{IJ}[\mathbf{R}(t)] \,.
\end{equation}
Both Ehrenfest dynamics \cite{ehrenfest1927bemerkung,miller1979classical} and the fewest-switches surface hopping (FSSH) method \cite{tully1990molecular,preston1971trajectory} have been used to solve Eq. (\ref{eq:quantum_classical_NAMD}) and describe excited-state phenomena~\cite{curchod2018ab,crespo2018recent,prezhdo2021modeling}. Within Ehrenfest dynamics, the nuclei evolve on the mean-field potential generated by the electronic wavefunction, and the equation of motion is written as
\begin{equation}
    \label{eq:Ehrenfest_dyn}
    M_{A}\ddot{\mathbf{R}}_{A}=-\sum_I|c_I|^2\nabla_{\mathbf{R}_{A}} E_I-\sum_{I\neq J}c_I^*c_J(E_J-E_I)\mathbf{d}_{IJ}^{{A}}
\end{equation}
Eq. (\ref{eq:Ehrenfest_dyn}) shows that
the NAC vectors enter explicitly the off-diagonal contribution to the forces.

The mean-field Ehrenfest approach, however, neglects the effects of electron-nuclear quantum correlations. To avoid this approximation, the FSSH method was introduced, where the classical trajectory evolves on a single active adiabatic potential energy surface $I$, and stochastic transitions between electronic states are introduced according to the quantum mechanical evolution of the electronic populations. State-resolved information is then obtained by averaging relevant quantities over several trajectories. During a short time interval $\Delta t$, the probability of a transition (hop) from a state $I$ to a state $J$ can be written as
\begin{equation}
    g_{I\rightarrow J}=\max\left[0,\frac{2\Delta t\,\mathrm{Re}\left[c_I^*c_J\,\dot{\mathbf{R}}\cdot\mathbf{d}_{IJ}\right]}{|c_I|^2}\right].
\end{equation}
Following a successful hop, the nuclear kinetic energy is adjusted to compensate for the change in electronic energy ($E_J-E_I$) and to conserve the total energy by rescaling the nuclear momenta along the direction of the NAC vector $\mathbf{d}_{IJ}$~\cite{tully1990molecular}.

Within Ehrenfest dynamics and in the FSSH method, the evolution of the electronic amplitudes $\{c_I(t)\}$ depends on the time-derivative coupling
\begin{equation}
    D_{IJ}(t)=\dot{\mathbf{R}}(t)\cdot\mathbf{d}_{IJ}[\mathbf{R}(t)]=\langle\Psi_I|\partial_t\Psi_J\rangle.
\end{equation}
This scalar quantity can in principle be evaluated directly with finite differences from the overlaps between electronic states at consecutive time steps, thus avoiding the explicit calculation of the full NAC vectors. Nevertheless, access to $\mathbf{d}_{IJ}$ remains necessary to describe the nuclear back-reaction in surface hopping and to provide the off-diagonal terms in Eq. (\ref{eq:Ehrenfest_dyn}).

More generally, $\mathbf{d}_{IJ}$ provides atom- and mode-resolved information on the nuclear motions responsible for electronic population transfer. For two electronic excited states $I$ and $J$, using Eq.~(\ref{eq:dIJ_elph}) we write the coupling $M_{IJ}^k$ associated with a vibrational mode $k$: 
\begin{equation}
    M_{IJ}^k=(E_J-E_I)\sum_{A}^{N_{\mathrm{at}}}\mathbf{d}_{IJ}^{{A}}\cdot\frac{\mathbf{e}_{A}^k}{\sqrt{M_{A}}}.
\end{equation}
where $\mathbf{e}_{A}^k$ is the component relative to atom $A$ of the $k$-th eigenvector of the dynamical matrix. Further, by expanding the electronic Hamiltonian to first order in the normal coordinates $Q_k$ relative to a reference geometry, we write the matrix elements
\begin{equation}
    H_{IJ}(\mathbf{Q})\simeq E_I(\mathbf{0})\delta_{IJ} + \sum_k g_{IJ}^kQ_k,
\end{equation}
with
\begin{equation}
    g_{IJ}^{k} =
    \begin{cases}
        M_{IJ}^{k} & {I\neq J} \\ -\sum_A^{N_\mathrm{at}} \mathbf{F}_I^{A} \cdot \mathbf{e}_{A}^k/\sqrt{M_{A}} & {I = J}
    \end{cases}
\end{equation}
and $\mathbf{F}_I^{A}=-\nabla_{\mathbf{R}_{A}}E_I$ being the excited-state force. Hence, the access to the NAC vectors, together with excited-state forces, provides a route to parameterize vibronic Hamiltonians from first principles. This parametrization is particularly useful to investigate avoided crossings and conical intersections, involving a small number of strongly coupled electronic states and vibrational modes. 

An example of non-adiabatic process where the evaluation of electron-phonon coupling matrix elements between excited states is necessary are the phonon-mediated non-radiative transitions between two electronic states $I$ and $J$ with the same spin, called internal conversion (IC) processes. They can be described using the Fermi's golden rule to obtain an internal conversion rate $\Gamma_{\mathrm{IC}}(T)$~\cite{alkauskas2014first,villani2026first},
\begin{equation}
    \label{eq:IC_rate}
    \Gamma_{\mathrm{IC}}(T)=\frac{2\pi}{\hbar}\sum_k^{N_{\mathrm{modes}}}|M_{IJ}^k|^2X_{IJ}^k(T),
\end{equation}
where $X_{IJ}^k(T)$ is the vibrational contribution at temperature $T$ associated with mode $k$,
\begin{equation}
    X_{IJ}^k(T)=\sum_{m,n}\rho_n(T)|\langle\Phi_{I,n}|Q_k|\Phi_{J,m}\rangle|^2\delta(E_{I,n}^{\mathrm{tot}}-E_{J,m}^{\mathrm{tot}}).
\end{equation}
Here, $|\Phi_{I,n}\rangle$ and $|\Phi_{J,m}\rangle$ denote the vibrational states associated with the initial and final electronic states, and $\rho_n(T)$ is the thermal population of the initial vibrational state. It was recently shown~\cite{villani2026first} that the calculation of the full NAC vectors is crucial to obtain quantitative agreement with experiment when describing the internal conversion processes occurring in the optical cycle of spin defects.

Having summarized the importance of evaluating NAC vectors when investigating non-adiabatic processes, we present next an efficient way of computing them.

\subsection{Lagrangian formulation of NACs in LR-TDDFT and $G_0W_0$-BSE}
The accurate evaluation of NAC vectors is computationally demanding, especially in extended and heterogeneous systems where large simulation cells are required. A direct calculation of the derivatives entering $\mathbf{d}_{IJ}$ would require solving the electronic-structure problem separately for each nuclear degree of freedom, leading to an unfavorable scaling with system size.

Previous work based on DFT has used either the equation-of-motion method or time-dependent perturbation theory~\cite{li2014first,zhang2018first}. Here we adopt the DMPT formalism within the Tamm-Dancoff approximation (TDA)~\cite{hirata1999time}, and use an extended Lagrangian approach that enables the efficient calculation of the NAC vectors for supercells with hundreds of atoms, using either (spin-flip) TDDFT or the BSE.

We start by writing the NAC vector $\mathbf{d}_{0I}$ between the ground state (GS) ($0$), and the $I$-th excited state (ES), and the NAC vector $\mathbf{d}_{IJ}$ between ES $I$ and ES $J$, in terms of single particle orbitals:
\begin{align}
    \label{eq:def_d0I_WEST}
    \mathbf{d}_{0I} &= \sum_{v\sigma} \langle \varphi_{v\sigma}(\mathbf{R}_0)|\frac{\dd }{\dd \mathbf{R}}| a_{I,v\sigma}(\mathbf{R})\rangle  \,, \\
    \label{eq:def_dIJ_WEST}
    \mathbf{d}_{IJ} &= \sum_{vv'\sigma} \langle a_{I,v\sigma}(\mathbf{R}_0)| \frac{\dd }{\dd \mathbf{R}} \big( |a_{J,v'\sigma}(\mathbf{R})\rangle\langle \varphi_{v'\sigma}(\mathbf{R})| \big) | \varphi_{v\sigma}(\mathbf{R}_0) \rangle \,,
\end{align}
where the derivatives are evaluated at a reference atomic geometry $\mathbf{R}_0$; indices $v=1,\dots,N_{\mathrm{occ},\sigma}$ and $\sigma=\uparrow,\downarrow$ denote the Kohn-Sham (KS) orbitals $|\varphi_{v\sigma}\rangle$; $|a_{I,v\sigma}\rangle$ are the excited-state response orbitals that define the linear change of the density matrix with respect to the ground state: $\Delta\rho_{I} = \sum_\sigma\sum_{v=1}^{N_{\mathrm{occ},\sigma}}|a_{I,v\sigma}\rangle\langle\varphi_{v\sigma}|$. The linear response orbitals are obtained by solving the following eigenvalue problem
\begin{equation}
    \label{eq:WEST-TDA}
    \left(\mathcal{D}+\mathcal{K}^\mathrm{1e}-\mathcal{K}^\mathrm{1d}\right)\mathcal{A}_I = \omega_I\mathcal{A}_I,
\end{equation}
where $\omega_I$ is the vertical excitation energy (VEE) from the ground to the $I$-th excited state and $\mathcal{A}_I = \{|a_{I,v\sigma}\rangle\}$ collects all linear-response orbitals. The term $(\mathcal{D}+\mathcal{K}^{1\mathrm{e}}-\mathcal{K}^{1\mathrm{d}})$ is the so-called Liouville superoperator, with the diagonal term $\mathcal{D}$ accounting for the single-particle energy difference between electrons and holes, and the exchange and direct terms $\mathcal{K}^{1\mathrm{e}}$ and $\mathcal{K}^{1\mathrm{d}}$ describing the electron-hole interaction. The (spin-flip) TDDFT and BSE formulations differ only in the specific definitions of $\mathcal{D}$, $\mathcal{K}^{1\mathrm{e}}$, and $\mathcal{K}^{1\mathrm{d}}$ (see Supporting Information).

A direct evaluation of the expressions in Eqs. (\ref{eq:def_d0I_WEST}) and (\ref{eq:def_dIJ_WEST}) would require computing $3\times N_{\mathrm{at}}$ orbital derivatives, which can be obtained, e.g., as finite differences of wave-function overlap terms by solving $6\times N_{\mathrm{at}}$ times the linear system in Eq. (\ref{eq:WEST-TDA}), or by solving suitable coupled-perturbed KS equations. To obtain an efficient implementation, we adopt instead an extended Lagrangian formalism, where a single auxiliary linear system, the so-called Handy-Schaefer $Z$-vector equation~\cite{handy1984evaluation}, is solved \emph{just once}, independently of the number of atoms in the system. This approach, which does not require the evaluation of any virtual state, was recently adopted to derive analytical excited-state TDDFT and BSE forces and implemented in the WEST code~\cite{jin2023excited,jin2026analytical}.

We introduce the Lagrangians:
\begin{align}
    \mathcal{L}_{0I} &= G_{0I}
    + \sum_{v\sigma} \langle Z_{0I,v\sigma}| \left( H^\mathrm{KS}_\sigma |\varphi_{v\sigma} \rangle - \sum_{v'} \Lambda_{vv',\sigma}|\varphi_{v'\sigma}\rangle \right) \,,
    \\
    \mathcal{L}_{IJ} &= G_{IJ}
    + \sum_{v\sigma} \langle Z_{IJ,v\sigma}| \left( H^\mathrm{KS}_\sigma |\varphi_{v\sigma} \rangle - \sum_{v'} \Lambda_{vv',\sigma}|\varphi_{v'\sigma}\rangle \right) \,,
\end{align}
where we defined the generating functions
\begin{align}
    \label{eq:def_G0I}
    G_{0I} &= \sum_{v\sigma} \langle \varphi_{v\sigma}(\mathbf{R}_0)|a_{I,v\sigma}(\mathbf{R})\rangle  \,, \\
    \label{eq:def_GIJ}
    G_{IJ} &= \sum_{vv'\sigma} \langle a_{I,v\sigma}(\mathbf{R}_0)|a_{J,v'\sigma}(\mathbf{R})\rangle\langle \varphi_{v'\sigma}(\mathbf{R})| \varphi_{v\sigma}(\mathbf{R}_0) \rangle \,,
\end{align}
whose total derivatives with respect to $\mathbf{R}$ yields the NAC vectors $\mathbf{d}_{0I}$ and $\mathbf{d}_{IJ}$ defined in Eqs. (\ref{eq:def_d0I_WEST}) and (\ref{eq:def_dIJ_WEST}), respectively. The terms $\Lambda_{vv',\sigma}$ are Lagrange multipliers enforcing the orthogonality of the $Z$-vectors $|Z_{0I,v\sigma}\rangle$ and $|Z_{IJ,v\sigma}\rangle$ with respect to the occupied ground-state orbitals $|\varphi_{v\sigma}\rangle$, while stationarity with respect to $\langle Z_{0I,v\sigma}|$, or $\langle Z_{IJ,v\sigma}|$, yields the KS equations. By requiring stationarity also with respect to $\langle\varphi_{v\sigma}|$, we obtain the NAC vectors as partial derivatives with respect to nuclear coordinates of the Lagrangians:
\begin{align}
    \mathbf{d}_{0I}
    &= \frac{\partial \mathcal{L}_{0I}}{\partial \mathbf{R}} \nonumber \\
    &= \int \mathrm{d} \mathbf{r} \frac{\partial V_{\mathrm{ext} (\mathbf{r})}}{\partial \mathbf{R}} \Delta \rho_{0I}^{(z)} (\mathbf{r}) \,, \\
    \mathbf{d}_{IJ}
    &= \frac{\partial \mathcal{L}_{IJ}}{\partial \mathbf{R}} \nonumber \\
    &= \frac{1}{\omega_{JI}}\int \mathrm{d} \mathbf{r} \frac{\partial V_{\mathrm{ext} (\mathbf{r})}}{\partial \mathbf{R}} \sum_{\sigma} \left[ \Delta \rho_{IJ,\sigma}^{(x)} (\mathbf{r}) + \Delta \rho^{(z)}_{IJ,\sigma} (\mathbf{r}) \right] \,,
\end{align}
where $\omega_{JI}=\omega_J-\omega_I$. We emphasize that only the calculation of the derivative of the external potential $V_{\mathrm{ext}}$ is required. This is a consequence of the Lagrangian formulation, which avoids the explicit calculation of $3\times N_{\mathrm{at}}$ orbital derivatives, and of the plane-wave formalism adopted here, which avoids the calculations of derivatives of terms coming from the overlap between atom-centered~\cite{li2014first} basis-set or projector-augmented wave~\cite{zhang2018first} formulations. The non-adiabatic coupling density terms $\Delta \rho_{0I}^{(z)}(\mathbf{r})$, $\Delta \rho_{IJ}^{(z)}(\mathbf{r})$, and $\Delta \rho_{IJ}^{(x)} (\mathbf{r})$ are defined as
\begin{align}
    \Delta \rho_{0I}^{(z)} (\mathbf{r}) & = \sum_{v\sigma} \varphi_{v\sigma}^* (\mathbf{r}) Z_{0I,v\sigma} (\mathbf{r}) \,,
    \\
    \Delta \rho_{IJ,\sigma}^{(z)} (\mathbf{r}) & = \sum_{v}\varphi_{v\sigma}^* (\mathbf{r}) Z_{IJ,v\sigma} (\mathbf{r}) \,,
    \\
    \Delta \rho_{IJ,\sigma}^{(x)} (\mathbf{r}) & = \sum_{v} a_{I,v\sigma}^* (\mathbf{r}) a_{J,v\sigma} (\mathbf{r})  -\sum_{vv'} \varphi^*_{v\sigma} (\mathbf{r}) \varphi_{v'\sigma} (\mathbf{r})\langle a_{I,v'\sigma}|a_{J,v\sigma}\rangle.
\end{align}
By imposing that $\mathcal{L}_{0I}$ and $\mathcal{L}_{IJ}$ are stationary with respect to $\langle\varphi_{v\sigma}|$, we obtain the respective Handy-Schaefer $Z$-vector equations~\cite{handy1984evaluation} for the terms $Z_{0I,v\sigma}(\mathbf{r})$ and $Z_{IJ,v\sigma}(\mathbf{r})$:
\begin{align}
    \label{eq:zvec_eq_d0I}
    \left(\mathcal{D}+\mathcal{K}^\mathrm{1e}-\mathcal{K}^\mathrm{1d}+\mathcal{K}^\mathrm{2e}-\mathcal{K}^\mathrm{2d}\right)\mathcal{Z}_{0I} = \mathcal{A}_I, \\
    \label{eq:zvec_eq_dIJ}
    \left(\mathcal{D}+\mathcal{K}^\mathrm{1e}-\mathcal{K}^\mathrm{1d}+\mathcal{K}^\mathrm{2e}-\mathcal{K}^\mathrm{2d}\right)\mathcal{Z}_{IJ} = \mathcal{U}_{IJ}.
\end{align}
The right-hand side of Eq. (\ref{eq:zvec_eq_dIJ}) is defined as $\mathcal{U}_{IJ}=\{-P_c^\sigma |u_{IJ,v\sigma}\rangle\}$, with $P_c^{\sigma}=1-\sum_v|\varphi_{v\sigma}\rangle\langle\varphi_{v\sigma}|$, and
\begin{equation}
    \label{eq:rhs_zvec_dIJ}
    |u_{IJ,v\sigma}\rangle = \frac{\delta \left[ \mathcal{A}_I^\dagger\left( \mathcal{D}+\mathcal{K}^\mathrm{1e}-\mathcal{K}^\mathrm{1d} \right)\mathcal{A}_J \right]}{\delta\langle\varphi_{v\sigma}|}.
\end{equation}
The LR-TDDFT and BSE formulations differ by the explicit expressions of the terms $\mathcal{D}$, $\mathcal{K}^{1\mathrm{e}}$, $\mathcal{K}^{1\mathrm{d}}$, $\mathcal{K}^\mathrm{2e}$ and $\mathcal{K}^\mathrm{2d}$ in Eqs. (\ref{eq:zvec_eq_d0I}) and (\ref{eq:zvec_eq_dIJ}), and for their functional derivatives in Eq. (\ref{eq:rhs_zvec_dIJ}). A detailed derivation of those terms and the comparison between (spin-flip)-LR-TDDFT and BSE is given in the Supporting Information. Here we emphasize that the NAC implementation benefits from the same acceleration techniques derived for the calculation of TDDFT~\cite{jin2023excited} and BSE~\cite{jin2026analytical} analytical excited-state forces. We also note that when solving the $Z$-vector equations and evaluating the $\mathcal{U}_{IJ}$ term in the BSE framework, we adopt the same approximations as in Ref.~\cite{jin2026analytical}. Specifically, we approximate the derivative of the quasi-particle Hamiltonian by that of the KS Hamiltonian, and we neglect the derivative of the screened Coulomb interaction. An assessment of these approximations has been given in Ref.~\cite{jin2026analytical}.

Solving the linear system of Eqs. (\ref{eq:zvec_eq_d0I}) or (\ref{eq:zvec_eq_dIJ}) represents the only additional cost for obtaining the NAC vectors relative to a standard TDDFT or BSE vertical excitation energies calculation. Finally, we note that if $I=J$, Eq. (\ref{eq:zvec_eq_dIJ}) reduces to the Z-vector equation for the excited-state forces~\cite{jin2023excited,jin2026analytical}.

\section{Results}

In this Section, we present our results for the NAC calculations in several systems ranging from prototypical molecules with few atoms, to solids with almost a thousand atoms. First, we verify the correctness and accuracy of our implementation by comparing with existing literature results. Next, we turn our attention to solids, specifically two prototypical spin-defective systems of interest for quantum technologies applications, and we discuss the efficiency and scaling of our implementation of the NAC coupling vectors.

\subsection{Molecular systems}
\begin{figure}[!h]
    \begin{minipage}[c]{1.0\linewidth}
    \centering
    \includegraphics[width=1.0\linewidth]{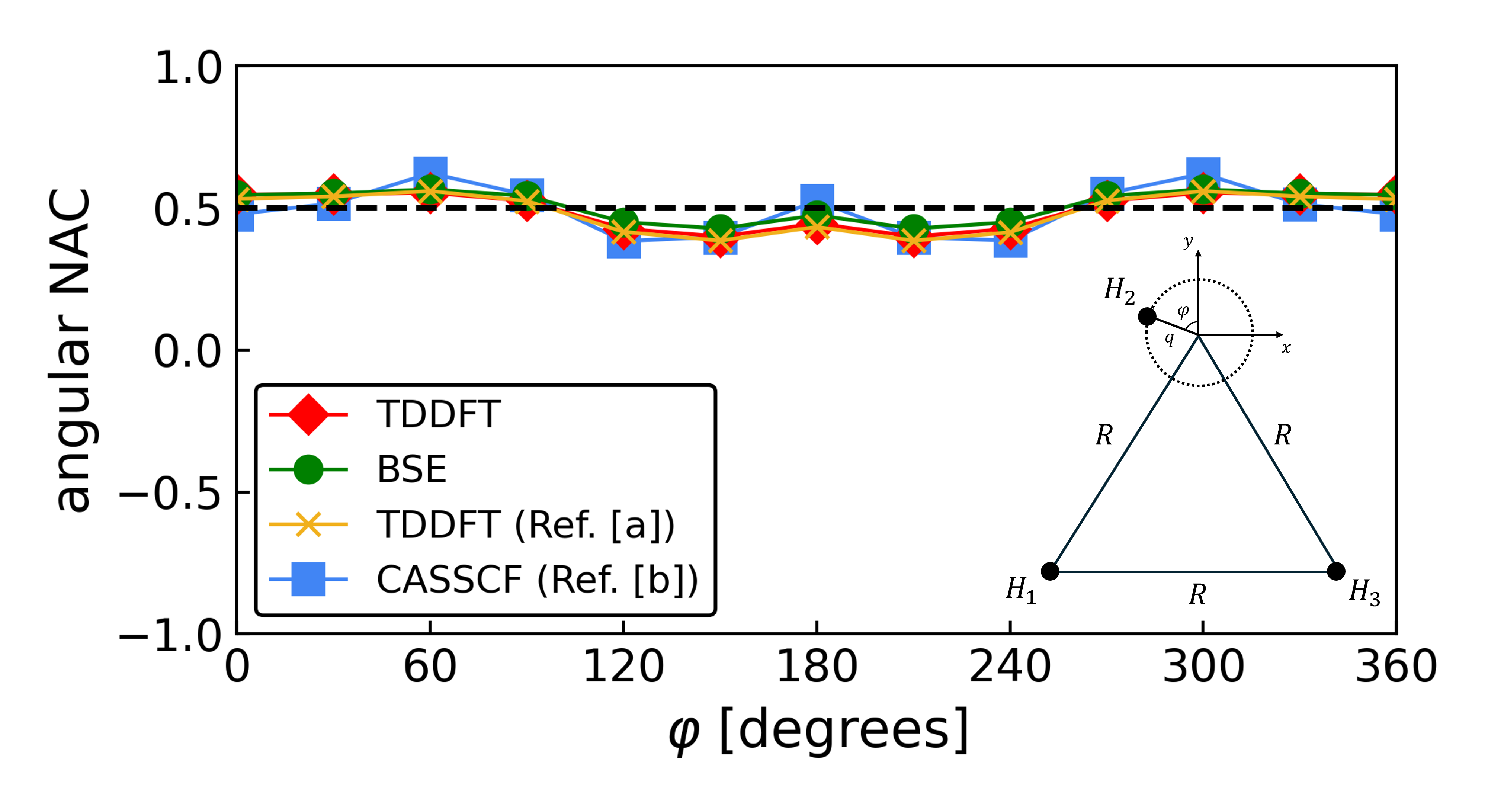}
    \end{minipage}
    \caption{Angular component of the non-adiabatic coupling (NAC) vector $\mathbf{d}_{01}\cdot \mathbf{{q}}_\varphi$ (see text) between the ground and first excited state of the H$_3$ trimer, computed with TDDFT (red diamonds) and BSE (green circles), as one H atom is displaced along a circle centered on the vertex of the triangle, as shown in the inset. Our results compare well with previous TDDFT (yellow crosses) and CASSCF (blue squares) results from Ref. [a,~\cite{hu2010nonadiabatic}] and Ref. [b,~\cite{abrol2001accurate}], respectively. The dashed line indicates the expected theoretical value $0.5$ required by the geometric-phase constraint on the loop integral around the conical intersection.}
    \label{fig:angular_NAC_H3}
\end{figure}

We first studied the H$_3$ trimer, which exhibits a conical intersection between the ground and first excited states: the two potential energy surfaces intersect when the three atoms lie at the vertices of an equilateral triangle. Starting from this configuration and displacing one of the three atoms along a circumference of radius $q$ centered at one of the vertices of the triangle, as shown in Fig.~\ref{fig:angular_NAC_H3}, provides a stringent test of the implementation of the NAC vectors. The H$_3$ trimer is a known Jahn-Teller system, where the line integral of the NAC vector $\mathbf{d}_{01}$ around a loop enclosing the conical intersection point is constrained by the associated geometric Berry phase to equal $\pi$~\cite{mead1979determination,abrol2001accurate}. In Fig.~\ref{fig:angular_NAC_H3} we show that the angular projection of the NAC vector, i.e., $\mathbf{d}_{01} \cdot \mathbf{{q}}_\varphi$, with $\mathbf{{q}}_\varphi=q\boldsymbol{\hat{\varphi}}$, computed with TDDFT and BSE as a function of the angular displacement $\varphi$ correctly oscillates around the value of $0.5$ predicted by the Jahn-Teller model, the equality holding in an infinitely small region surrounding the intersection point $(q\to0)$. Our computed values of the angular NAC compare well with CASSCF and TDDFT reference calculations from Refs.~\cite{abrol2001accurate} and ~\cite{hu2010nonadiabatic}, respectively. Here, we used the LDA functional, consistent with the literature, a norm-conserving pseudopotential, and a kinetic-energy cutoff of 70 Ry for the wavefunctions. Again, consistent with the literature, we choose the distance $R=1.044$~\AA~between hydrogen atoms, and we set the contour radius $q=0.3$~\AA.

\begin{figure}[!h]
    \begin{minipage}[c]{1.0\linewidth}
    \centering
    \includegraphics[width=1.0\linewidth]{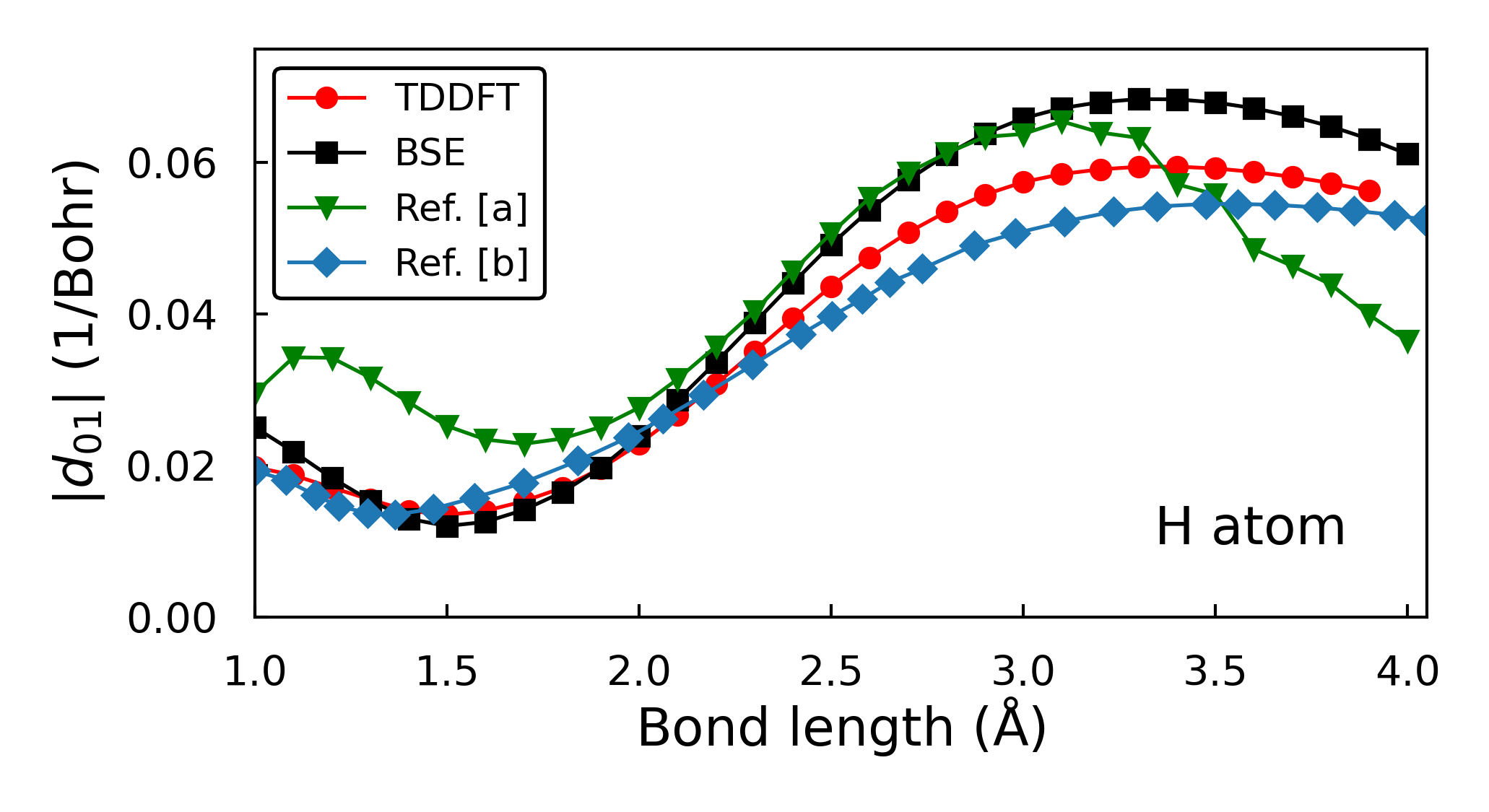}
    \end{minipage}
    \caption{Non-adiabatic coupling (NAC) vector  $\mathbf{d}_{01}$ between the ground and first excited state of the LiH molecule, as a function of bond length, computed with TDDFT (red circles) and BSE (black squares), compared with the results of Ref. [a,~\cite{zhang2018first}] (green triangles, obtained with TDDFT without the Tamm-Dancoff Approximation (TDA) and projector-augmented wave pseudopotentials and plane-wave basis sets and Ref. [b, \cite{li2014first}] (blue diamonds, obtained with TDDFT within the TDA and an atom-centered Gaussian basis set).}
    \label{fig:LiH_comparison}
\end{figure}

Next, we considered the NAC $\mathbf{d}_{01}$ between the ground state $1{}^1\Sigma^+$ and the first excited state $2{}^1\Sigma^+$ of the LiH molecule, whose only non-zero components are those along the bond axis. We compared our computed TDDFT and BSE results as a function of the bond length with the values reported in Ref.~\cite{li2014first} and \cite{zhang2018first}. Both papers implement the analytical NAC vector within LR-TDDFT; Refs.~\cite{li2014first} uses the cc-pVDZ atom-centered Gaussian-orbital basis set~\cite{kendall1992electron} and the TDA, whereas \cite{zhang2018first} uses projector-augmented wave pseudopotentials and plane-wave basis set, without the TDA. Our results are in reasonably good agreement with those of Ref.~\cite{li2014first}, as shown in Fig.~\ref{fig:LiH_comparison}; the difference with Ref.~\cite{zhang2018first} may be due, at least in part, to the use of the TDA or to the use of different pseudopotentials. For the LiH molecule, we carried out calculations with the PBE functional, consistent with the reference literature, using norm-conserving pseudopotentials, and we adopted a kinetic-energy cutoff of 60 Ry for the wavefunctions.

\begin{figure}[!h]
    \begin{minipage}[c]{1.0\linewidth}
    \centering
    \includegraphics[width=1.0\linewidth]{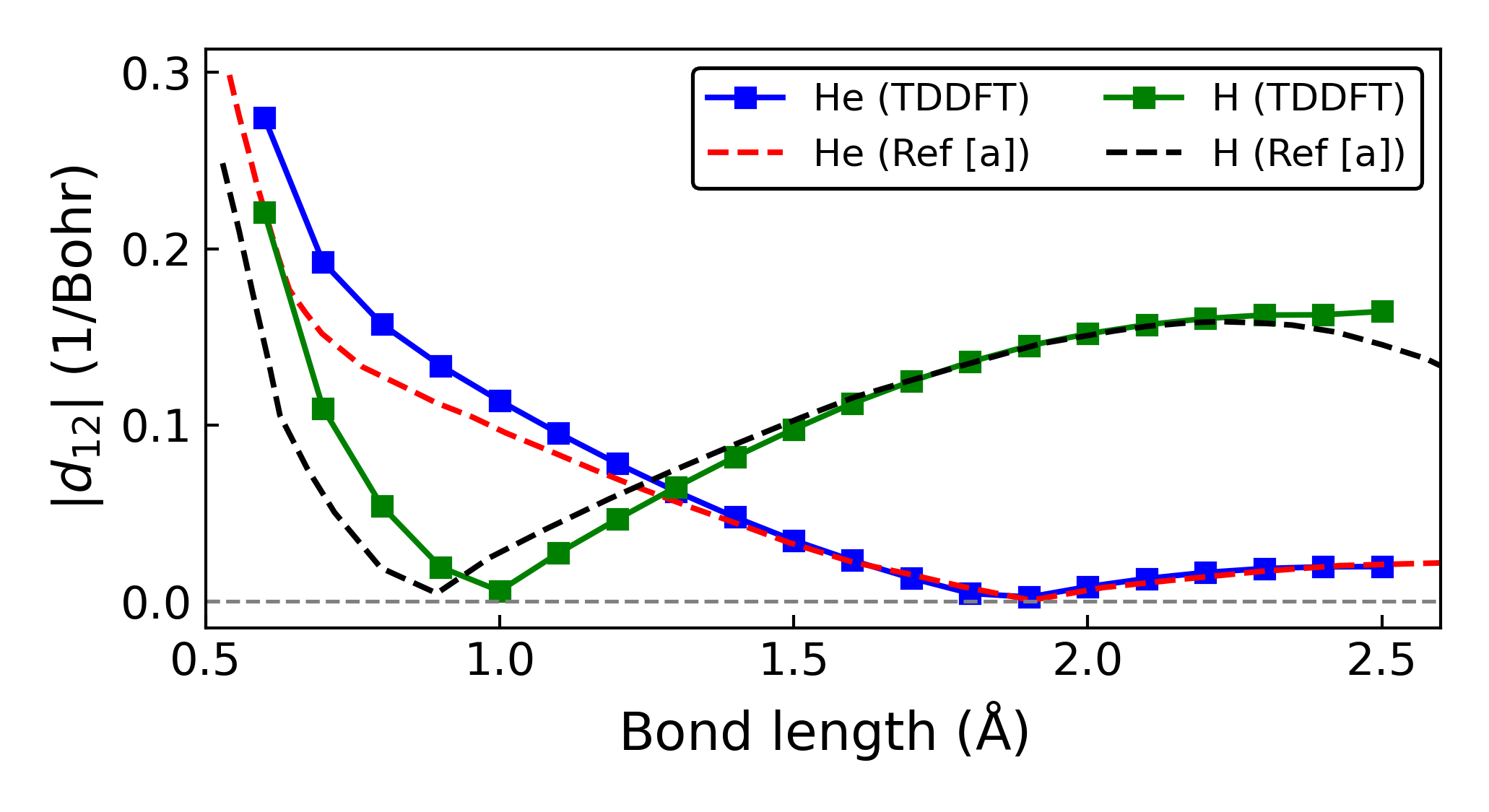}
    \end{minipage}
    \caption{Non-adiabatic coupling vector $\mathrm{d}_{12}$ between the first and second $^1\Sigma^+$ excited states of the HeH$^+$ dimer, computed as a function of the bond length and compared with the values of Ref. [a,~\cite{zhang2018first}].}
    \label{fig:HeH_literature_comparison}
\end{figure}

We then considered the HeH$^+$ dimer and computed the NAC $\mathbf{d}_{12}$ between the first two excited states that possess $^1\Sigma^+$ character; the only non-zero components are those along the bond axis. In Fig.~\ref{fig:HeH_literature_comparison} we show a good agreement over a broad range of bond length values between our computed TDDFT values and those obtained in Ref.~\cite{zhang2018first} using TDDFT as well. We attribute the slight deviations observed for bond lengths $\lesssim1$~\AA~to the use of projector-augmented waves pseudopotentials and the absence of the TDA in Ref.~\cite{zhang2018first}. For consistency, we used again the PBE functional; however we used norm-conserving pseudopotentials, with a kinetic-energy cutoff of 80 Ry for the wavefunctions.

As a final verification, for both dimers, in the Supporting Information, we compare the values of the NAC vectors obtained analytically against those computed by taking finite differences of the generating functions $G_{0I}$ and $G_{IJ}$ [Eqs. (\ref{eq:def_G0I}) and (\ref{eq:def_GIJ}), respectively] with respect to atomic displacement. The results show good agreement.

\subsection{Periodic systems}
\begin{figure}[!h]
    \begin{minipage}[c]{1.0\linewidth}
    \centering
    \includegraphics[width=1.0\linewidth]{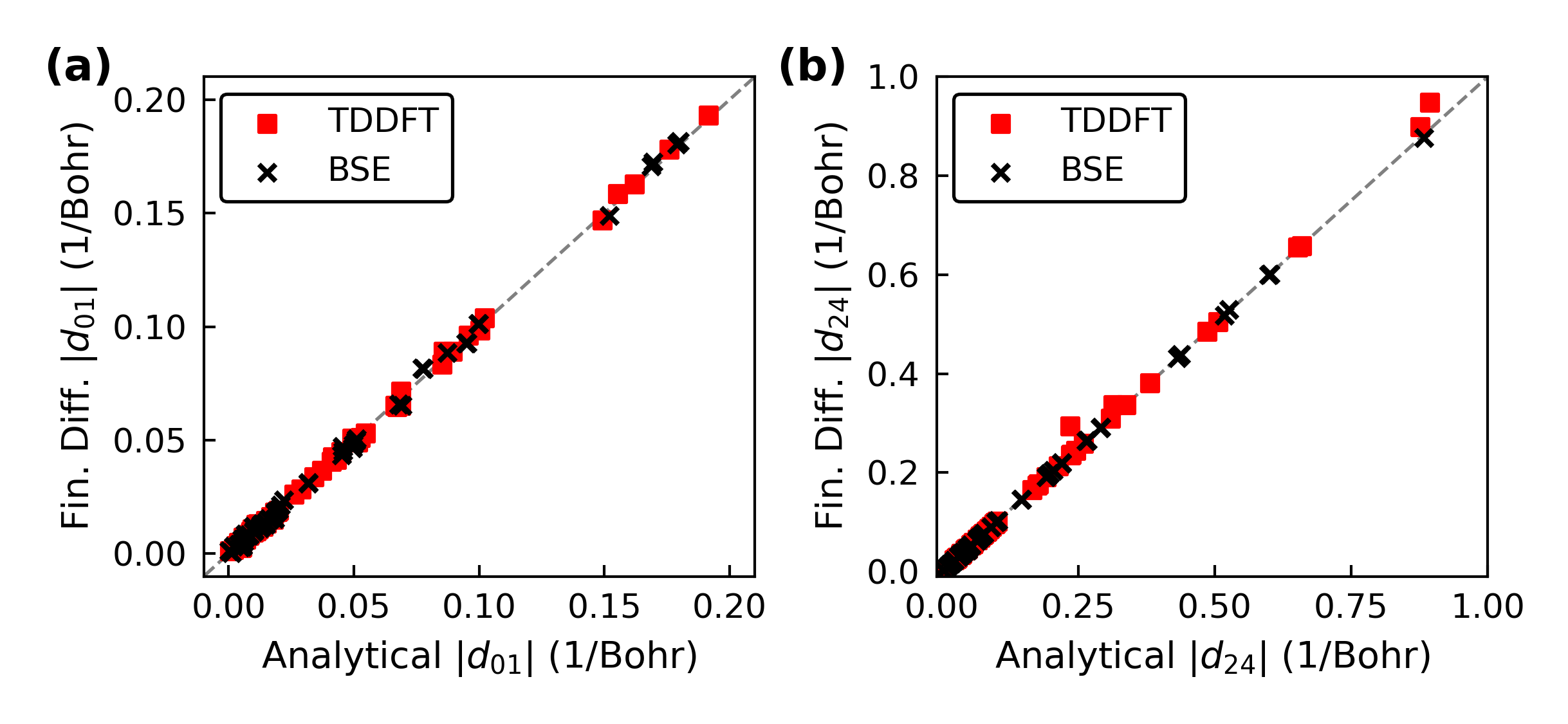} 
    \end{minipage}
    \caption{Non-adiabatic coupling vectors computed by finite differences versus the same quantity evaluated analytically, for each atom of a supercell with 62 C atoms and an NV$^-$ center. Panel \textbf{(a)}: absolute values of the NAC vector $|\mathbf{d}_{01}^{A}|$ between the ${}^3\mathrm{A}_2$ ground and ${}^3\mathrm{E}$ first excited state. Panel \textbf{(b)}: absolute values of the NAC vector $|\mathbf{d}_{24}^{A}|$ between the excited states ${}^1\mathrm{A}_1$ and ${}^1\mathrm{E}$.}
    \label{fig:NVD_comparison}
\end{figure}

We now turn our attention to periodic systems. First, we tested the internal consistency of the TDDFT and BSE implementations by using the negatively charged nitrogen vacancy (NV$^-$) center in diamond, a prototypical spin-defective system widely studied for its promise for quantum technology applications~\cite{galli2026strategies}. Its optical properties have been extensively and successfully studied using both TDDFT and BSE approaches. We chose a 63-atom supercell to verify our implementation against the calculation of NAC vectors by finite differences. We then used larger, 999-atom cells for our GPU scaling benchmark, discussed below. We computed the NAC $\mathbf{d}_{01}$ between the triplet ground state ${}^3\mathrm{A}_2$ and the triplet excited state ${}^3\mathrm{E}$, and the NAC $\mathbf{d}_{24}$ between the singlet excited states ${}^1\mathrm{A}_1$ and ${}^1\mathrm{E}$; the latter calculations leverage the capability of WEST to treat spin-flip excitations in large solid-state systems. We used norm-conserving pseudopotentials in both calculations; for the GS-ES NAC we used the DDH functional with a kinetic-energy cutoff of 80 Ry, while for the ES-ES NAC we used the PBE functional for computational simplicity.
% and a kinetic-energy cutoff of 100 Ry for the wavefunctions.
As shown in Fig.~\ref{fig:NVD_comparison}, the analytical NAC vectors computed with TDDFT and BSE agree well with their respective finite-difference references, confirming the internal consistency of the Lagrangian-based analytical implementation for solid-state, many-electron systems. We emphasize again that the calculation of NAC vectors within the Lagrangian formalism only requires solving the $Z$-vector equation linear systems, on top of the underlying VEE calculation, as opposed to the $6\times N_{\mathrm{at}}=378$ VEE calculations required for the finite-differences approach.

\subsubsection*{Internal conversion processes in spin-defects}
\begin{figure}[!h]
    \begin{minipage}[c]{1.0\linewidth}
    \centering
    \includegraphics[width=1.0\linewidth]{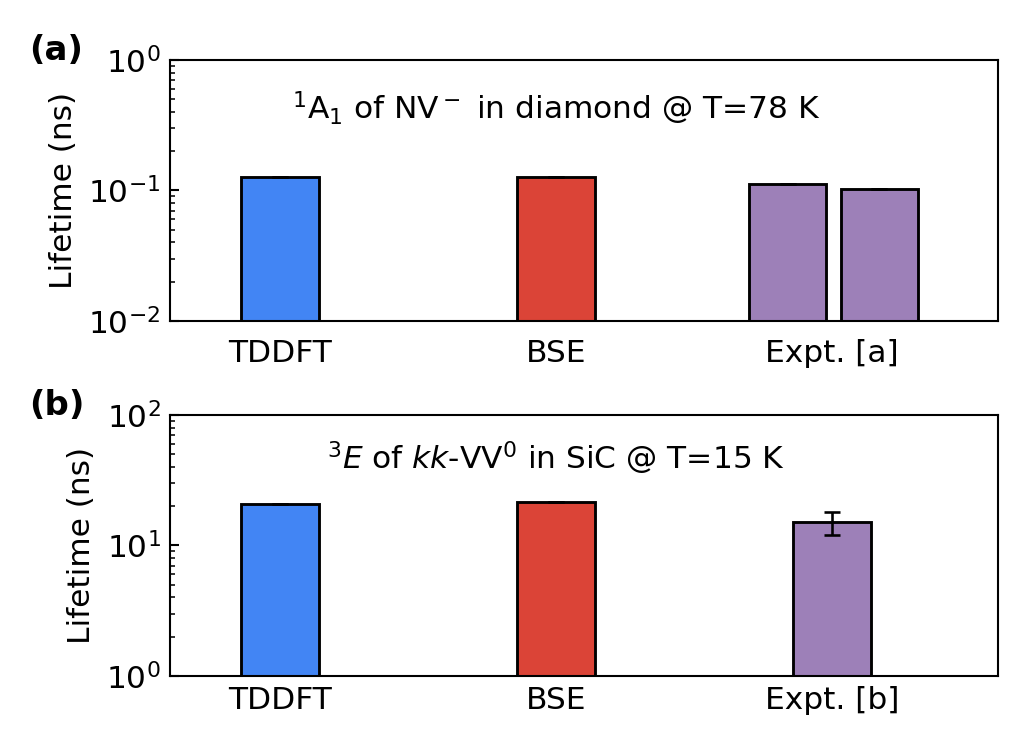}
    \end{minipage}
    \caption{\textbf{(a)} Lifetime of the ${}^1\mathrm{A}_1$ singlet state of the NV$^-$ center in diamond obtained using non-adiabatic coupling vectors computed with TDDFT~\cite{villani2026first} and BSE, and with all phonon modes [Eq. (\ref{eq:IC_rate})], compared with ultrafast infrared transition spectroscopy measurements [a,~\cite{ulbricht2018excited}]. In our calculations, we used the DDH functional and a 215-atom simulation cell, with a kinetic-energy cutoff of 60 Ry. \textbf{(b)} Lifetime of the ${}^3\mathrm{E}$ triplet state of the \textit{kk}-VV$^0$ center in 4H hexagonal silicon carbide obtained using non-adiabatic coupling vectors computed with TDDFT~\cite{villani2026first} and BSE, and with all phonon modes [Eq. (\ref{eq:IC_rate})], compared with experimental results from Ref.  [b,~\cite{falk2014electrically}]. In our calculations, we used the DDH functional and a 398-atom simulation cell, with a kinetic-energy cutoff of 60 Ry.}
    \label{fig:NVD_NRTR}
\end{figure}

Our efficient calculation of the full NAC vectors, resolved over all $3\times N_{\mathrm{at}}$ atomic coordinates, gives access to unprecedented insight into non-adiabatic processes in solids. For example, we could include the contribution of all phonon modes in the calculation of internal conversion processes, which was key to obtain a good agreement with experiments for spin defects in diamond and in silicon carbide (SiC)~\cite{villani2026first}. Here, we extend the calculations of Ref. ~\cite{villani2026first} to the $G_0W_0$-BSE framework and we report in Fig. \ref{fig:NVD_NRTR} our computed lifetimes---defined as the inverse of the sum of internal conversion and radiative rates~\cite{villani2026first}---for the ${}^1\mathrm{A}_1$ singlet state of the NV$^-$ in diamond and for the ${}^3E$ triplet state of the $kk$ configuration of the neutral divacancy ($kk$-VV$^0$) in SiC. The agreement between TDDFT and BSE, both starting from the hybrid functional DDH, is remarkable and shows that, at least for these two spin defects, rates can be well described at the hybrid TDDFT level, without the need to compute the full dielectric matrix, as done within $G_0W_0$-BSE. We also note that our computed TDDFT and BSE values agree well with experiment.

\subsection{Scaling of calculations}
\begin{figure}[!h]
    \begin{minipage}[c]{1.0\linewidth}
    \centering
    \includegraphics[width=1.0\linewidth]{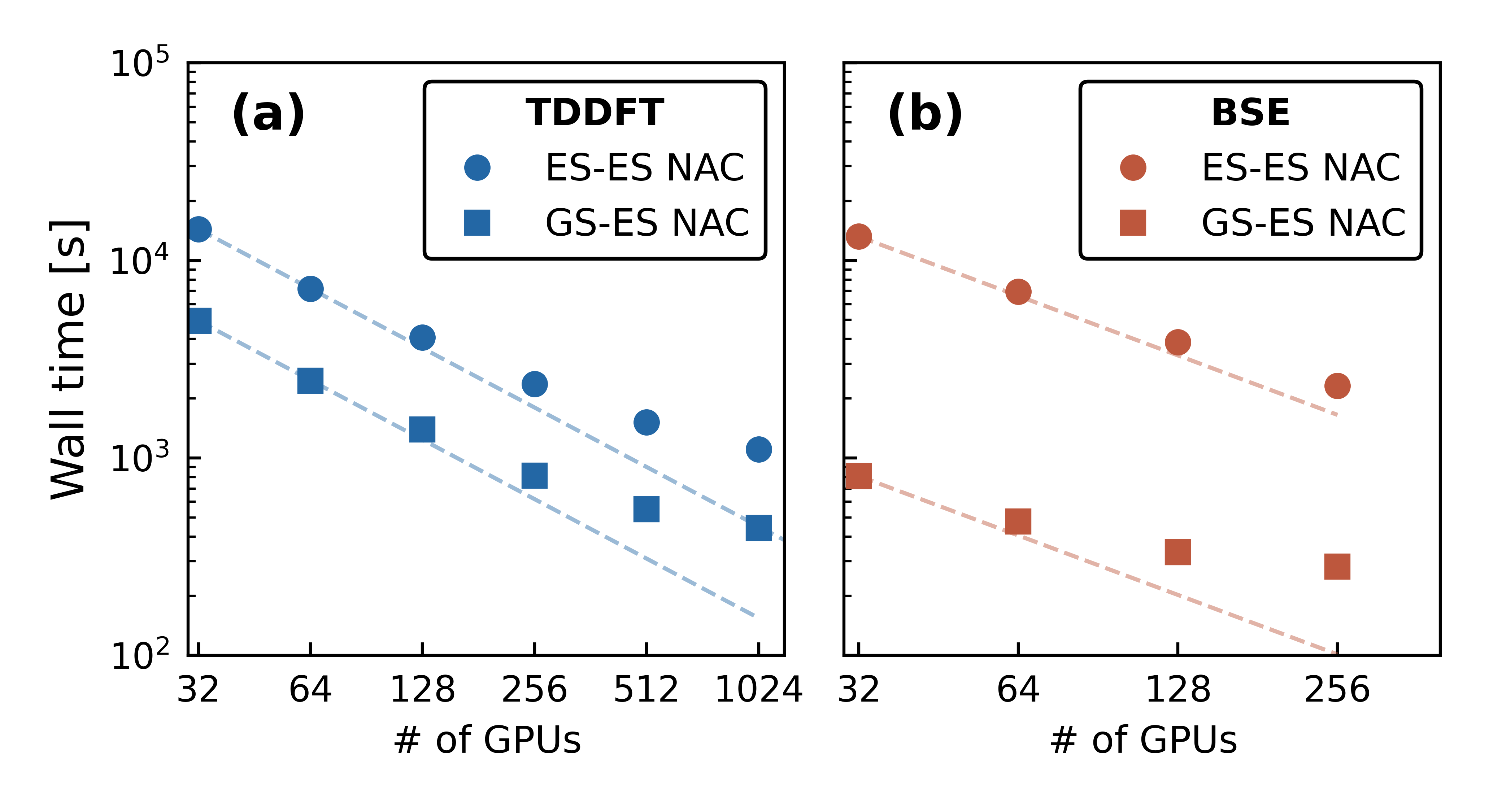}
    \end{minipage}
    \caption{Wall-time scaling as a function of the number of GPUs for TDDFT and BSE calculations of non-adiabatic coupling vectors between the triplet ground and first excited state (GS-ES NAC) and between the two singlet excited states (ES-ES NAC) for an NV$^-$ center in diamond, in a 999-atom cell. We used the DDH hybrid functional to obtain TDDFT results shown in \textbf{(a)}, and the PBE functional for BSE calculations shown in \textbf{(b)}.}
    \label{fig:time_scaling}
\end{figure}

Finally, we show the efficient time scaling of NAC calculations in the WEST code using, as an example, the NV$^-$ center in a 999-atom diamond supercell. We carried out TDDFT calculations with the dielectric-dependent hybrid (DDH) functional and BSE calculations with the PBE semi-local functional, both on the GPU partition of the Perlmutter supercomputer at NERSC. For an increasing number of GPUs, we computed the GS-ES NAC between the $^3E$ and $^3A_2$ triplet states and the ES-ES NAC between the $^1E$ and $^1A_1$ singlet states, the latter requiring a spin-flip formulation in order to capture the multi-reference nature of the excited states. In Fig. \ref{fig:time_scaling}, we show our results. Calculations exhibit a good strong scaling with respect to the number of GPUs, comparable to that reported for TDDFT and BSE excited-state force calculations in WEST~\cite{yu2026west}. At fixed GPU count, the ES-ES NAC is moderately more expensive than the GS-ES NAC because of the additional terms in Eq. (\ref{eq:rhs_zvec_dIJ}), while the favorable scaling with the number of GPUs is preserved in all cases. For comparison, a finite-difference evaluation would require $6\times N_\mathrm{at}\approx6000$ vertical-excitation calculations for this cell, whereas the present approach requires one such calculation plus one $Z$-vector equation solution.

\section{Conclusions}
We presented an analytical formulation of non-adiabatic coupling vectors within the linear-response TDDFT and the $G_0W_0$-BSE frameworks based on density matrix perturbation theory in the plane-wave pseudopotential formalism. Our approach is based on an extended Lagrangian formalism within the Tamm-Dancoff approximation, can utilize both semi-local and hybrid functionals, and includes the calculation of spin-flip excitations. The NAC vectors are obtained by solving a \emph{single} Handy-Schaefer $Z$-vector equation, irrespective of the number of atoms in the system, and the calculations do not require the evaluation of either empty electronic states or explicit orbital derivatives with respect to the $3\times N_\mathrm{at}$ nuclear coordinates. We implemented the analytical equations in the WEST code~\cite{yu2026west}, which provides hierarchical parallelization schemes and GPU acceleration, enabling the efficient calculation of NAC vectors for systems with hundreds to thousands of atoms.

We verified the implementation for molecules and solids, and we compared with existing results in the literature, including for the H$_3$ trimer, and the LiH and HeH$^+$ dimers. For the NV$^-$ center in diamond, we showed that analytical triplet GS-ES and singlet ES-ES NAC vectors computed with the (spin-flip) TDDFT and BSE approaches agree with finite difference calculations. Further, we presented results for a 999-atom NV in diamond supercell with the DDH hybrid functional, and showed that both GS-ES and ES-ES calculations show good strong scaling on GPUs, comparable to that of excited-state forces. We computed internal conversion rates and lifetimes of the singlet state of the NV$^-$ center in diamond and for the triplet state of the $kk$-VV$^0$ divacancy in SiC using $G_0W_0$-BSE NAC vectors, finding remarkable agreement between the results previously obtained with TDDFT~\cite{villani2026first} and with experiments~\cite{ulbricht2018excited,falk2014electrically}.

Overall, the framework introduced here enables the study of non-adiabatic processes in large-scale systems using advanced electronic structure methods. Importantly, our formulation paves the way to efficient molecular dynamics simulations including non-adiabatic effects, and to the generation of high-fidelity datasets required for the machine learning of excited-state forces and NAC vectors~\cite{muller2025machine}.

\section*{Acknowledgments}
We gratefully acknowledge fruitful discussions with Enrico Drigo. The computational work was supported by the Midwest Integrated Center for Computational Materials (MICCoM) as part of the Computational Materials Sciences Program funded by the U.S. Department of Energy and the study of spin defects was supported by AFOSR grant \# FA95502210370. This research used resources of the National Energy Research Scientific Computing Center (NERSC), a DOE Office of Science User Facility supported by the Office of Science of the U.S. Department of Energy under Contract No. ERCAP0036175 and resources of the University of Chicago Research Computing Center (RCC). The Flatiron Institute is a division of the Simons Foundation.

\section*{Data and Software Availability}
The code, inputs and data that support the findings of this article are openly available through the Qresp platform~\cite{govoni2019qresp} at {\texttt{https://paperstack.uchicago.edu/}}. The WEST code is openly available at the website {\texttt{https://west-code.org/}}.

\section*{Supporting Information Statement}
The Supporting Information is available free of charge at https://pubs.acs.org/doi/10.1021/acs.jctc.XXXXXXX.
\\ 
Comparison of the TDDFT, spin-flip TDDFT, and G$_0$W$_0$-BSE formulations (Table S1); explicit expressions for the Z-vector equation terms and the right-hand-side derivation for excited-state--excited-state NAC vectors; finite-difference NAC expressions; analytical versus finite-difference NAC vectors for LiH and HeH$^+$ (Figure S1) (PDF)

\printbibliography

\end{document}

\setcounter{secnumdepth}{3}

\maketitle 

\section{Comparison between TDDFT and BSE formulations}
The linear-response (LR) time-dependent density-functional theory (TDDFT)~\cite{jin2023excited} and the $G_0W_0$ Bethe-Salpeter equation (BSE)~\cite{rocca2010ab,ping2013electronic,rocca2012solution} frameworks implemented in the WEST code for the calculation of excited-state properties are both derived based on density-matrix perturbation theory (DMPT)~\cite{mcweeny1959density,furche2001density}. The underlying idea is that neutral electronic excitations, i.e., excitations that conserve the total number of electrons, induced by a time-dependent perturbation, such as an electric field, can be described as the poles of the linear-response function of the system to that perturbation. Then, from the linearized Liouville-von Neumann equation for the time evolution of the electronic one-body density matrix $\hat{\rho}$ of that system, upon applying the Tamm-Dancoff approximation (TDA)~\cite{hirata1999time} (i.e. neglecting de-excitation---or anti-resonant---processes), we obtain the following eigenvalue problem,
\begin{equation}
    \label{eq:VEE_eq_TDA}
    \left(\mathcal{D}+\mathcal{K}^\mathrm{1e}-\mathcal{K}^\mathrm{1d}\right)\mathcal{A}_I=\omega_I\mathcal{A}_I \,,
\end{equation}
where $\omega_I$ is the vertical excitation energy (VEE) of state $I$ with respect to the ground-state energy, and $\mathcal{A}_I=\{|a_{I,v\sigma}\rangle:v=1,\dots,N_{\mathrm{occ},\sigma};\;\sigma=\uparrow,\downarrow\}$ collects the excited-state response orbitals that define the linear change $\Delta\rho_{I}(\mathbf{r})$ of the density matrix with respect to the ground state,
\begin{equation}
    \Delta\rho_{I}(\mathbf{r}) = \sum_\sigma\sum_{v=1}^{N_{\mathrm{occ},\sigma}} \varphi^*_{v\sigma}(\mathbf{r})a_{I,v\sigma}(\mathbf{r}) \,.
\end{equation}
The LR-TDDFT and $G_0W_0$-BSE formulations differ in the Hamiltonian used to describe the unperturbed system, which yields different expressions for the terms $\mathcal{D}$, $\mathcal{K}^\mathrm{1e}$, and $\mathcal{K}^\mathrm{1d}$ entering the definition of the Liouville super-operator in the left-hand side of Eq.~(\ref{eq:VEE_eq_TDA}). The spin-flip (SF) formulation~\cite{shao2003spin,wang2004time} extends LR-TDDFT to include neutral excitations that bring an electron from the spin channel $\sigma$ to the opposite spin channel $\widetilde{\sigma}$. The spin-flip linear change $\Delta\rho_{I,\sigma}^{\mathrm{SF}}(\mathbf{r})$ of the density matrix with respect to the ground state resolved for the spin channel $\sigma$ reads
\begin{equation}
    \Delta\rho_{I,\sigma}^{\mathrm{SF}}(\mathbf{r}) = \sum_{\widetilde{v}=1}^{N_{\mathrm{occ},\widetilde{\sigma}}} \varphi^*_{\widetilde{v}\widetilde{\sigma}}(\mathbf{r}) a_{I,\widetilde{v}\sigma}(\mathbf{r}) \,,
\end{equation}
and therefore $\mathcal{A}_I=\{|a_{I,\widetilde{v}\sigma}\rangle:\widetilde{v}=1,\dots,N_{\mathrm{occ},\widetilde{\sigma}};\;\sigma=\uparrow,\downarrow\}$. In Tab.~\ref{tab:TDDFT_BSE_comparison} we compare the expressions for the terms $\mathcal{D}$, $\mathcal{K}^\mathrm{1e}$, and $\mathcal{K}^\mathrm{1d}$ in the different formulations. The diagonal term $\mathcal{D}$ accounts for the single-particle energy difference between electrons and holes; the $G_0W_0$-BSE expression differs from that of (SF)-TDDFT: the Kohn-Sham (KS) Hamiltonian $H^{\mathrm{KS}}$ and eigenvalues $\varepsilon_{v\sigma}$ are present in the latter while the quasi-particle (QP) Hamiltonian $H^{\mathrm{QP}}$ and energies $\varepsilon^{\mathrm{QP}}_{v\sigma}$ are present in the former. The exchange and direct terms $\mathcal{K}^{1\mathrm{e}}$ and $\mathcal{K}^{1\mathrm{d}}$ describe the electron-hole interactions, with the $G_0W_0$-BSE and (SF)-TDDFT expressions differing in the definition of the interaction kernels, as shown in Table \ref{tab:TDDFT_BSE_comparison}. In particular, for TDDFT and for its SF version, the interaction kernels in the exchange term $\mathcal{K}^\mathrm{1e}$ are, respectively  
\begin{equation}
    f_{\mathrm{Hxc},\sigma\sigma'}^{\mathrm{loc}}(\mathbf{r},\mathbf{r}') = v_c(\mathbf{r},\mathbf{r}') + \left.\frac{\delta V^{\mathrm{loc}}_{\mathrm{xc},\sigma}(\mathbf{r})}{\delta\rho_{\sigma'}(\mathbf{r}')}\right|_{\left(\rho^0,\nabla\rho^0\right)} \,,
\end{equation}
and 
\begin{equation}
    f_{\mathrm{xc}}^{\mathrm{loc,SF}}(\mathbf{r},\mathbf{r}') = \left.\frac{V_{\mathrm{xc},\sigma}^{\mathrm{loc}}(\mathbf{r}) - V_{\mathrm{xc},\widetilde{\sigma}}^{\mathrm{loc}}(\mathbf{r}')}{\rho_\sigma(\mathbf{r}) - \rho_{\widetilde{\sigma}}(\mathbf{r}')}\right|_{\left(\rho^0,\nabla\rho^0\right)}\delta(\mathbf{r},\mathbf{r}'), \qquad \sigma\neq\widetilde{\sigma} \,,
\end{equation}
where $v_c(\mathbf{r},\mathbf{r}')$ is the bare Coulomb potential, $V^{\mathrm{loc}}_{\mathrm{xc},\sigma}(\mathbf{r})$ is the local part of the exchange-correlation potential, and $\rho_{\sigma}(\mathbf{r})$ is the electron density of the spin channel $\sigma$. The interaction kernel in the exchange term $\mathcal{K}^\mathrm{1e}$ in $G_0W_0$-BSE is the bare Coulomb potential $v_c(\mathbf{r},\mathbf{r}')$. For the direct terms, the (SF)-TDDFT interaction kernel is given by the bare Coulomb potential $v_c(\mathbf{r},\mathbf{r}')$ screened by the fraction of exact exchange $\alpha_{\mathrm{EXX}}$; this latter term is zero in local and semi-local descriptions. The $G_0W_0$-BSE interaction kernel is given by the statically screened Coulomb interaction $W(\mathbf{r},\mathbf{r}')$, that we evaluate using the projective dielectric eigenpotential (PDEP) technique within the random phase approximation~\cite{wilson2008efficient,wilson2009iterative,nguyen2012improving},
\begin{equation}
    \label{eq:def_Wstat}
    W(\mathbf{r},\mathbf{r}') = v_c(\mathbf{r},\mathbf{r}') + \frac{1}{\Omega}\sum_{a=1}^{N_{\mathrm{pdep}}}\widetilde{\phi}_a(\mathbf{r})\frac{\lambda_a}{1-\lambda_a}\widetilde{\phi}^*_a(\mathbf{r}') \,,
\end{equation}
where $\Omega$ is the volume of the simulation cell, $\widetilde{\phi}_a(\mathbf{r})=\int \dd \mathbf{r}'v^{1/2}_c(\mathbf{r},\mathbf{r}')\phi_a(\mathbf{r}')$, and $\lambda_a$ and $|\phi_a\rangle$ are the leading eigenvalues and eigenvectors of the symmetrized irreducible density-density response function. Unlike conventional electron-hole-basis approaches, our BSE formulation avoids constructing and inverting the dielectric matrix and removes the need to converge excitation energies with respect to the number of occupied and unoccupied orbitals. 
\begin{table}[!hbt]
\centering
\caption{Comparison between the explicit expressions of the terms entering in the definition of the TDA eigenvalue problem Eq.~(\ref{eq:VEE_eq_TDA}) for the TDDFT and BSE formulations.}
\label{tab:TDDFT_BSE_comparison}
\renewcommand{\arraystretch}{2.2}
\resizebox{\textwidth}{!}{%
\begin{tabular}{c|c|c|c}
    \hline \hline
    & $(\mathcal{D}\mathcal{A}_I)_{v\sigma}$
    & $(\mathcal{K}^{1e}\mathcal{A}_I)_{v\sigma}$
    & $(\mathcal{K}^{1d}\mathcal{A}_I)_{v\sigma}$ \\
    \hline
    TDDFT 
    & $\hat{P}_{c}^{\sigma}(\hat{H}_\sigma^{\mathrm{KS}}-\varepsilon_{v\sigma})|a_{I,v\sigma}\rangle$
    & $\hat{P}_{c}^{\sigma}\int d\mathbf{r}'\,\sum_{\sigma'} f_{\mathrm{Hxc},\sigma\sigma'}^{\mathrm{loc}}(\mathbf{r},\mathbf{r}')\Delta\rho_{I,\sigma'}(\mathbf{r}')|\varphi_{v\sigma}\rangle$
    & $\alpha_{\mathrm{EXX}}\hat{P}_c^{\sigma}\sum_{v'}^{N_{\mathrm{occ}}^{\sigma}}\int d\mathbf{r}'\,v_c(\mathbf{r},\mathbf{r}')\varphi_{v'\sigma}^*(\mathbf{r}')\varphi_{v\sigma}(\mathbf{r}')|a_{I,v'\sigma}\rangle$ \\
    SF-TDDFT 
    & $\hat P_{c}^{\sigma}(\hat H_{\sigma}^{\mathrm{KS}}-\varepsilon_{\widetilde{v}\widetilde{\sigma}})|a_{I,\widetilde{v}\sigma}\rangle$
    & $\hat P_{c}^{\sigma}\,\int d\mathbf{r}'\,f_{\mathrm{xc}}^{\mathrm{loc,SF}}(\mathbf{r},\mathbf{r}')\Delta\rho_{I}^{\mathrm{SF}}(\mathbf{r}')\,|\varphi_{\widetilde{v}\widetilde{\sigma}}\rangle$
    & $\alpha_{\mathrm{EXX}}\hat P_{c}^{{\sigma}}\sum_{v'}^{N_\mathrm{occ}^{\widetilde{\sigma}}}\int\!d\mathbf r'\,v_c(\mathbf r,\mathbf r')\varphi_{v'\widetilde{\sigma}}^*(\mathbf r')\varphi_{\widetilde{v}\widetilde{\sigma}}(\mathbf  r')|a_{I,v'\sigma}\rangle$ \\
    $G_0W_0$-BSE 
    & $\hat{P}_c^{\sigma}(\hat{H}^{\mathrm{QP}}_\sigma-\varepsilon_{v,\sigma}^{\mathrm{QP}})|a_{I,v\sigma}\rangle$
    & $\hat{P}_c^{\sigma}\int d\mathbf{r}'\,v_c(\mathbf{r},\mathbf{r}')\Delta\rho_{I}(\mathbf{r}')|\varphi_{v\sigma}\rangle$ 
    & $\hat{P}_c^{\sigma}\sum_{v'}^{N_\mathrm{occ}^{\sigma}}\int d\mathbf{r}'\,W(\mathbf{r},\mathbf{r}')\varphi_{v'\sigma}^*(\mathbf{r}')\varphi_{v\sigma}(\mathbf{r}')|a_{I,v'\sigma}\rangle$ \\
    \hline \hline
\end{tabular}%
}
\end{table}

\section*{Explicit expressions for the terms in the $Z$-vector equations}
We now give an explicit expression of the terms defining the $Z$-vector equations---Eq.~(31) and Eq.~(32) in the main text---that we rewrite here:
\begin{align}
    \label{eq:zvec_eq_d0I_SM}
    \left(\mathcal{D}+\mathcal{K}^\mathrm{1e}-\mathcal{K}^\mathrm{1d}+\mathcal{K}^\mathrm{2e}-\mathcal{K}^\mathrm{2d}\right)\mathcal{Z}_{0I} = \mathcal{A}_I, \\
    \label{eq:zvec_eq_dIJ_SM}
    \left(\mathcal{D}+\mathcal{K}^\mathrm{1e}-\mathcal{K}^\mathrm{1d}+\mathcal{K}^\mathrm{2e}-\mathcal{K}^\mathrm{2d}\right)\mathcal{Z}_{IJ} = \mathcal{U}_{IJ}.
\end{align}
Both equations are obtained from the stationarity of the Lagrangian functionals with respect to the occupied KS orbitals. 
% \subsubsection*{The left-hand side} 
Following the definitions of $\mathcal{L}_{0I}$ and $\mathcal{L}_{IJ}$ in Eq.~(22) and Eq.~(23) of the main text, respectively, we note that the expressions for the operators entering the left-hand side of the $Z$-vector equations are the same for both the BSE and TDDFT frameworks; the terms $\mathcal{D}$, $\mathcal{K}^{\mathrm{1e}}$, and $\mathcal{K}^{\mathrm{1d}}$ correspond to the TDDFT definitions given in Table \ref{tab:TDDFT_BSE_comparison}; the terms $\mathcal{K}^{\mathrm{2e}}$ and $\mathcal{K}^{\mathrm{2d}}$ read as follows
\begin{align} 
    \left(\mathcal{K}^{\mathrm{2e}}\mathcal{A}_I\right)_{v\sigma} &= \hat{P}_c^{\sigma} \int d\mathbf{r}' \sum_{\sigma'} \, f_{\mathrm{Hxc},\sigma\sigma'}^{\mathrm{loc}}(\mathbf{r},\mathbf{r}')\sum_{v'=1}^{N_\mathrm{occ,\sigma'}} a_{I,v'\sigma'}^{*}(\mathbf{r}')\,\varphi_{v'\sigma'}(\mathbf{r}')\,|\varphi_{v\sigma}\rangle \,, \\
    \left(\mathcal{K}^{\mathrm{2d}}\mathcal{A}_I\right)_{v\sigma} &= \alpha_{\mathrm{EXX}}\, \hat{P}_c^{\sigma} \sum_{v'=1}^{N_{\mathrm{occ,\sigma}}} \int d\mathbf{r}'\, v_c(\mathbf{r},\mathbf{r}')\, a_{I,v'\sigma}^{*}(\mathbf{r}')\,\varphi_{v\sigma}(\mathbf{r}')\,|\varphi_{v'\sigma}\rangle\,,
\end{align} 
while for the spin-flip case it holds
\begin{align}
    \left(\mathcal{K}^{\mathrm{2e}}\mathcal{A}_I\right)_{v\sigma}^{(\mathrm{SF})} &= \hat{P}_c^{\sigma} \int d\mathbf{r}' \, f_{\mathrm{Hxc},\sigma\sigma'}^{\mathrm{loc,SF}}(\mathbf{r},\mathbf{r}')\sum_{v'=1}^{N_\mathrm{occ,\sigma}} a_{I,v'\widetilde{\sigma}}^{*}(\mathbf{r}')\,\varphi_{v'\sigma}(\mathbf{r}')\,|\varphi_{v\widetilde{\sigma}}\rangle \,, \\
    \left(\mathcal{K}^{\mathrm{2d}}\mathcal{A}_I\right)_{v\sigma}^{(\mathrm{SF})} &= \alpha_{\mathrm{EXX}}\, \hat{P}_c^{\sigma} \sum_{v'=1}^{N_{\mathrm{occ,\sigma}}} \int d\mathbf{r}'\, v_c(\mathbf{r},\mathbf{r}')\, a_{I,v'\widetilde{\sigma}}^{*}(\mathbf{r}')\,\varphi_{v\widetilde{\sigma}}(\mathbf{r}')\,|\varphi_{v'\sigma}\rangle\,.
\end{align} 
% \subsubsection*{The right-hand side} 
The right-hand side of the $Z$-vector equations correspond to the functional variation of the generating functions $G_{0I}$ and $G_{IJ}$, respectively. While the derivation of the right-hand side of the $Z$-vector equation Eq.~(\ref{eq:zvec_eq_d0I_SM}) for $\mathbf{d}_{0I}$ is straightforward, we show here how the right-hand side of the $Z$-vector equation Eq.~(\ref{eq:zvec_eq_dIJ_SM}) for the NAC vector $\mathbf{d}_{IJ}$ is obtained from the generating function $G_{IJ}$ defined in Eq.~(25) of the main text; it is also reported below:
\begin{equation}
    \label{eq:def_GIJ_SM}
    G_{IJ} = \sum_{vv'\sigma} \langle a_{I,v\sigma}(\mathbf{R}_0)|a_{J,v'\sigma}(\mathbf{R})\rangle\langle \varphi_{v'\sigma}(\mathbf{R})| \varphi_{v\sigma}(\mathbf{R}_0) \rangle \,.
\end{equation}
Taking its first-order variation at the reference geometry $\mathbf R_0$, we obtain
\begin{align}
    \delta G_{IJ}={}&\sum_{v\sigma}\langle a_{I,v\sigma}|\delta a_{J,v\sigma}\rangle\notag+\sum_{vv'\sigma}\langle a_{I,v\sigma}|a_{J,v'\sigma}\rangle
    \langle\delta\varphi_{v'\sigma}|\varphi_{v\sigma}\rangle.
\end{align} 
In the density-matrix perturbation theory formulation, the linear-response orbitals transform covariantly under unitary rotations of the occupied KS manifold. Therefore, the generating function is invariant under such rotations and the independent orbital variations can be restricted to the conduction subspace, $\hat P_{c}^{\sigma}|\delta\varphi_{v\sigma}\rangle=|\delta\varphi_{v\sigma}\rangle$. Consequently, $\langle\delta\varphi_{v'\sigma}|\varphi_{v\sigma}\rangle=0$, and hence 
\begin{equation}
    \delta G_{IJ}=\sum_{v\sigma}\langle a_{I,v\sigma}|\delta a_{J,v\sigma}\rangle.
\end{equation} 
Then, by taking the first-order variation of the TDA eigenvalue problem Eq.~(\ref{eq:VEE_eq_TDA}), projecting onto a different excited state $I\ne J$, and using the orthonormality of the eigenvectors we obtain the following expression: 
\begin{equation}
    \omega_{JI}\sum_{v\sigma}\langle a_{I,v\sigma}|\delta a_{J,v\sigma}\rangle = \mathcal{A}_I^\dagger \delta\left[ \mathcal{D} + \mathcal{K}^\mathrm{1e} - \mathcal{K}^\mathrm{1d} \right] \mathcal{A}_J,
\end{equation}
where $\omega_{JI}=\omega_J-\omega_I$. From the previous expressions, we finally obtain the right-hand side of the $Z$-vector equation as expressed in Eq.~(33) of the main text:
\begin{equation}
    \label{eq:rhs_zvec_dIJ_SM}
    u_{IJ,v\sigma} (\mathbf{r}) = \dfrac{\delta \left[ \mathcal{A}_I^{\dagger} \left( \mathcal{D} + \mathcal{K}^{1e} - \mathcal{K}^{1d} \right) \mathcal{A}_J \right]}{\delta \varphi^{\ast}_{v\sigma}(\mathbf{r})} \,,
\end{equation}
where the factor $1/\omega_{JI}$ is retained in the final expression for the NAC vector [Eq.~(27) in the main text]. This latter choice is particularly useful for numerical implementations, since it eliminates sources of instabilities in the solution of the linear system when $\omega_{JI} \to 0$, i.e. near conical intersections and avoided crossings. Since the above derivation relies only on the structure of the TDA eigenvalue problem, it applies to both LR-TDDFT and $G_0W_0$-BSE, with their respective definitions of the Liouville superoperator, and in what follows we give an explicit expression for the derivatives of each term. 
\subsubsection*{TDDFT}
In the TDDFT formulation we have:
\begin{equation}
\begin{aligned}
    \dfrac{\delta \left( \mathcal{A}_I^{\dagger}\mathcal{D} \mathcal{A}_J\right)}{\delta \varphi^{\ast}_{v\sigma}(\mathbf{r})} &= \varphi_{v\sigma} (\mathbf{r}) \sum_{\sigma'} \int \mathrm{d} \mathbf{r'} f_{\mathrm{Hxc},\sigma\sigma'}^{\mathrm{loc}} (\mathbf{r,r'}) \Delta \rho_{IJ,\sigma'}^{(x)}(\mathbf{r'}) \\
    &- \alpha_{\mathrm{EXX}} \sum_{v'=1}^{N_{\mathrm{occ},\sigma}} a_{J,v'\sigma} (\mathbf{r}) \int \mathrm{d} \mathbf{r'} v_c (\mathbf{r,r'}) a^{\ast}_{I,v'\sigma} (\mathbf{r'}) \varphi_{v\sigma}(\mathbf{r'}) \\
    &+ \alpha_{\mathrm{EXX}} \sum_{v'=1}^{N_{\mathrm{occ},\sigma}} \sum_{v''=1}^{N_{\mathrm{occ},\sigma}} \varphi_{v''\sigma} (\mathbf{r}) \int \mathrm{d} \mathbf{r''}  a^{\ast}_{I,v'\sigma} (\mathbf{r''}) a_{J,v''\sigma} (\mathbf{r''}) \int \mathrm{d} \mathbf{r'} v_c(\mathbf{r}, \mathbf{r}') \varphi^{\ast}_{v'\sigma} (\mathbf{r'}) \varphi_{v\sigma} (\mathbf{r'}) \\
    &+ (I \leftrightarrow J) \,,
\end{aligned}
\end{equation}
\begin{equation}
\begin{aligned}
    \dfrac{\delta \left( \mathcal{A}_I^{\dagger}\mathcal{K}^{\mathrm{1e}} \mathcal{A}_J\right)}{\delta \varphi^{\ast}_{v\sigma}(\mathbf{r})} &= a_{J,v\sigma} (\mathbf{r}) \sum_{\sigma'} \int \mathrm{d} \mathbf{r'} f_{\mathrm{Hxc},\sigma\sigma'}^{\mathrm{loc}} (\mathbf{r,r'})
    \Delta \rho_{I,\sigma'}^{\ast} (\mathbf{r'}) \\
    &- \sum_{v'=1}^{N_{\mathrm{occ},\sigma}} a_{J,v'\sigma}(\mathbf{r}) \int \mathrm{d} \mathbf{r'} \varphi_{v'\sigma}^{\ast} (\mathbf{r'}) \varphi_{v\sigma} (\mathbf{r'}) \sum_{\sigma'} \int \mathrm{d} \mathbf{r''} f_{\mathrm{Hxc},\sigma\sigma'}^{\mathrm{loc}} (\mathbf{r',r''}) \Delta \rho_{I,\sigma'}^{\ast} (\mathbf{r''}) \\
    &+ \varphi_{v\sigma}(\mathbf{r}) \sum_{\sigma^{\prime}} \sum_{\sigma^{\prime\prime}} \int \mathrm{d} \mathbf{r^{\prime}} \int \mathrm{d} \mathbf{r^{\prime\prime}} g_{\mathrm{xc},\sigma\sigma'\sigma''}(\mathbf{r,r',r''})
    \Delta \rho^{\ast}_{I,\sigma^{\prime}} (\mathbf{r^{\prime}}) \Delta \rho_{J,\sigma^{\prime\prime}} (\mathbf{r^{\prime\prime}}) \\
    &+ (I \leftrightarrow J) \,,
\end{aligned}
\end{equation}
\begin{equation}
\begin{aligned}
    \dfrac{\delta \left( \mathcal{A}_I^{\dagger}\mathcal{K}^{\mathrm{1d}} \mathcal{A}_J\right)}{\delta \varphi^{\ast}_{v\sigma}(\mathbf{r})} &=  \alpha_{\mathrm{EXX}} \sum_{v'=1}^{N_{\mathrm{occ},\sigma}} \varphi_{v'\sigma} (\mathbf{r}) \int \mathrm{d} \mathbf{r'} v_c (\mathbf{r,r'}) a_{I,v'\sigma}^{\ast}(\mathbf{r'}) a_{J,v\sigma} (\mathbf{r'}) \\
    &- \alpha_{\mathrm{EXX}} \sum_{v'=1}^{N_{\mathrm{occ},\sigma}} a_{J,v'\sigma} (\mathbf{r}) \int \mathrm{d} \mathbf{r'} \sum_{v''=1}^{N_{\mathrm{occ},\sigma}} a^{\ast}_{I,v''\sigma} (\mathbf{r'}) \varphi_{v\sigma} (\mathbf{r'}) \int \mathrm{d} \mathbf{r''} v_c (\mathbf{r',r''}) \varphi^{\ast}_{v'\sigma} (\mathbf{r''}) \varphi_{v''\sigma} (\mathbf{r''}) \\
    &+ (I \leftrightarrow J) \,,
\end{aligned}
\end{equation}
where $g_{\mathrm{xc},\sigma\sigma'\sigma''}(\mathbf{r,r',r''})$ is the second-order functional derivative of the exchange-correlation potential with respect
to the electronic density
\begin{equation}
    g_{\mathrm{xc},\sigma\sigma'\sigma''}^{\mathrm{loc}}(\mathbf{r},\mathbf{r}',\mathbf{r}'')
= \left.\frac{\delta^{2} V_{\mathrm{xc},\sigma}^{\mathrm{loc}}(\mathbf{r})}
{\delta\rho_{\sigma'}(\mathbf{r}')\,\delta\rho_{\sigma''}(\mathbf{r}'')}\right|_{(\rho^{0},\nabla\rho^{0})}\,.
\end{equation}
\subsubsection*{Spin-flip TDDFT}
The expressions in the spin-flip TDDFT case are:
\begin{equation}
\begin{aligned}
    \dfrac{\delta \left( \mathcal{A}_I^{\dagger}\mathcal{D} \mathcal{A}_J\right)}{\delta \varphi^{\ast}_{v\sigma}(\mathbf{r})} &= \varphi_{v\sigma} (\mathbf{r}) \sum_{\sigma'} \int \mathrm{d} \mathbf{r'} f_{\mathrm{Hxc},\sigma\sigma'}^{\mathrm{loc}} (\mathbf{r,r'}) \Delta \rho_{IJ,\sigma'}^{\mathrm{SF,}(x)}(\mathbf{r'}) \\
    &- \alpha_{\mathrm{EXX}} \sum_{v'=1}^{N_{\mathrm{occ},\widetilde{\sigma}}} a_{J,v'\sigma} (\mathbf{r}) \int \mathrm{d} \mathbf{r'} v_c (\mathbf{r,r'}) a^{\ast}_{I,v'\sigma} (\mathbf{r'}) \varphi_{v\sigma}(\mathbf{r'}) \\
    &+ \alpha_{\mathrm{EXX}} \sum_{v'=1}^{N_{\mathrm{occ},\sigma}} \sum_{v''=1}^{N_{\mathrm{occ},\sigma}} \varphi_{v''\sigma} (\mathbf{r}) \int \mathrm{d} \mathbf{r''}  a^{\ast}_{I,v'\widetilde{\sigma}} (\mathbf{r''}) a_{J,v''\widetilde{\sigma}} (\mathbf{r''}) \int \mathrm{d} \mathbf{r'} v_c(\mathbf{r}, \mathbf{r}') \varphi^{\ast}_{v'\sigma} (\mathbf{r'}) \varphi_{v\sigma} (\mathbf{r'}) \\
    &+ (I \leftrightarrow J) \,,
\end{aligned}
\end{equation}
where
\begin{equation}
    \Delta \rho_{IJ,\sigma}^{\mathrm{SF},(x)}(\mathbf{r}) = \sum_{v=1}^{N_{\text{occ},\widetilde{\sigma}}} a_{I,v\sigma}^{\ast} (\mathbf{r}) a_{J,v\sigma} (\mathbf{r}) - \sum_{v=1}^{N_{\text{occ},\widetilde{\sigma}}} \sum_{v'=1}^{N_{\text{occ},\widetilde{\sigma}}} \varphi^{\ast}_{v\widetilde{\sigma}}(\mathbf{r}) \varphi_{v'\widetilde{\sigma}}(\mathbf{r}) \int \mathrm{d} \mathbf{r'}  a^{\ast}_{I,v\sigma}(\mathbf{r'}) a_{J,v'\sigma}(\mathbf{r'}),
\end{equation}
then we have
\begin{equation}
\begin{aligned}
    \dfrac{\delta \left( \mathcal{A}_I^{\dagger}\mathcal{K}^{\mathrm{1e}} \mathcal{A}_J\right)}{\delta \varphi^{\ast}_{v\sigma}(\mathbf{r})}
    &= a_{J,v\widetilde{\sigma}} (\mathbf{r}) \int \mathrm{d} \mathbf{r'} f_{\mathrm{xc}}^{\mathrm{loc,SF}} (\mathbf{r,r'})
    \Delta \rho_{I,\widetilde{\sigma}}^{\mathrm{SF}\ast} (\mathbf{r'}) \\
    &- \sum_{v'=1}^{N_{\mathrm{occ},\widetilde{\sigma}}} a_{J,v'\sigma}^(\mathbf{r}) \int \mathrm{d} \mathbf{r'} \varphi_{v'\widetilde{\sigma}}^{\ast} (\mathbf{r'}) \varphi_{v\sigma} (\mathbf{r'}) \int \mathrm{d} \mathbf{r''} f_{\mathrm{xc}}^{\mathrm{loc,SF}} (\mathbf{r',r''}) \Delta \rho_{I,\sigma}^{\mathrm{SF}\ast} (\mathbf{r''}) \\
    &+ \varphi_{v\sigma}(\mathbf{r}) \int \mathrm{d} \mathbf{r^{\prime}} \int \mathrm{d} \mathbf{r^{\prime\prime}} g_{\mathrm{xc},\sigma}^{\mathrm{loc,SF}}(\mathbf{r,r',r''}) \sum_{\sigma^{\prime}} 
    \Delta \rho^{\mathrm{SF}\ast}_{I,\sigma^{\prime}} (\mathbf{r^{\prime}}) \Delta \rho^{\mathrm{SF}}_{J,\sigma^{\prime}} (\mathbf{r^{\prime\prime}}) \\
    &+ (I \leftrightarrow J) \,,
\end{aligned}
\end{equation}
where $g_{\mathrm{xc},\sigma}^{\mathrm{loc,SF}}(\mathbf{r},\mathbf{r}',\mathbf{r}'')$ is the second-order functional derivative of the exchange-correlation potential with respect to the electronic density
\begin{equation}
    g_{\mathrm{xc},\sigma}^{\mathrm{loc,SF}}(\mathbf{r},\mathbf{r}',\mathbf{r}'') =
    \begin{dcases}
    -\left.\frac{V_{\mathrm{xc},\uparrow}^{\mathrm{loc}}(\mathbf{r}'') - V_{\mathrm{xc},\downarrow}^{\mathrm{loc}}(\mathbf{r}'')}
    {\left[\rho_{\uparrow}(\mathbf{r}'') - \rho_{\downarrow}(\mathbf{r}'')\right]^{2}}\right|_{(\rho^{0},\nabla\rho^{0})}
    \delta(\mathbf{r}'',\mathbf{r})\,\delta\left(\mathbf{r}'',\mathbf{r}'\right) \\ 
    \quad +\left.\frac{f_{\mathrm{xc},\uparrow\uparrow}^{\mathrm{loc}}(\mathbf{r}'',\mathbf{r}) - f_{\mathrm{xc},\downarrow\uparrow}^{\mathrm{loc}}(\mathbf{r}'',\mathbf{r})}
    {\rho_{\uparrow}(\mathbf{r}'') - \rho_{\downarrow}(\mathbf{r}'')}\right|_{(\rho^{0},\nabla\rho^{0})}
    \delta\left(\mathbf{r}'',\mathbf{r}'\right), & \sigma=\uparrow \\  \\
    \left.\frac{V_{\mathrm{xc},\uparrow}^{\mathrm{loc}}(\mathbf{r}'') - V_{\mathrm{xc},\downarrow}^{\mathrm{loc}}(\mathbf{r}'')}
    {\left[\rho_{\uparrow}(\mathbf{r}'') - \rho_{\downarrow}(\mathbf{r}'')\right]^{2}}\right|_{(\rho^{0},\nabla\rho^{0})}
    \delta(\mathbf{r}'',\mathbf{r})\,\delta\left(\mathbf{r}'',\mathbf{r}'\right) \\ 
    \quad +\left.\frac{f_{\mathrm{xc},\uparrow\downarrow}^{\mathrm{loc}}(\mathbf{r}'',\mathbf{r}) - f_{\mathrm{xc},\downarrow\downarrow}^{\mathrm{loc}}(\mathbf{r}'',\mathbf{r})}
    {\rho_{\uparrow}(\mathbf{r}'') - \rho_{\downarrow}(\mathbf{r}'')}\right|_{(\rho^{0},\nabla\rho^{0})}
    \delta\left(\mathbf{r}'',\mathbf{r}'\right), & \sigma=\downarrow
    \end{dcases} \,\,,
\end{equation}
and finally
\begin{equation}
\begin{aligned}
    \dfrac{\delta \left( \mathcal{A}_I^{\dagger}\mathcal{K}^{\mathrm{1d}} \mathcal{A}_J\right)}{\delta \varphi^{\ast}_{v\sigma}(\mathbf{r})} &= \alpha_{\mathrm{EXX}} \sum_{v'=1}^{N_{\mathrm{occ},\sigma}} \varphi_{v'\sigma} (\mathbf{r}) \int \mathrm{d} \mathbf{r'} v_c (\mathbf{r,r'}) a_{I,v'\widetilde{\sigma}}^{\ast}(\mathbf{r'}) a_{J,v\widetilde{\sigma}} (\mathbf{r'}) \\
    &+ \alpha_{\mathrm{EXX}} \sum_{v'=1}^{N_{\mathrm{occ},\widetilde{\sigma}}} a_{J,v'\sigma} (\mathbf{r}) \int \mathrm{d} \mathbf{r'} \sum_{v''=1}^{N_{\mathrm{occ},\widetilde{\sigma}}} a^{\ast}_{I,v''\sigma} (\mathbf{r'}) \varphi_{v\sigma} (\mathbf{r'}) \int \mathrm{d} \mathbf{r''} v_c (\mathbf{r',r''}) \varphi^{\ast}_{v'\widetilde{\sigma}} (\mathbf{r''}) \varphi_{v''\widetilde{\sigma}} (\mathbf{r''}). \\
    &+ (I \leftrightarrow J) \,.
\end{aligned}
\end{equation}
\subsubsection*{$G_0W_0$-BSE}
To compute the derivatives in the BSE framework, we adopt the same approximations used and tested in Ref.~\cite{jin2026analytical} to derive BSE excited-state forces. Specifically, (i) we approximate the derivative of the quasi-particle Hamiltonian by that of the Kohn-Sham Hamiltonian, $\delta\hat{H}^{\mathrm{QP}}/\delta\langle\varphi|\approx\delta\hat{H}^{\mathrm{KS}}/\delta\langle\varphi|$, which is equivalent to using a scissor-operator approximation $\hat{H}^{\mathrm{QP}} \approx \hat{H}^{\mathrm{KS}} -\hat{P}_c^{\sigma}\Delta_{\mathrm{sci.}}$, and (ii) we neglect the derivative of the screened Coulomb interaction $\delta W/\delta\langle\varphi|\approx0$. The derivative of the first term in the right-hand side of Eq.~(\ref{eq:rhs_zvec_dIJ_SM}) in the BSE formulation is
\begin{equation}
\begin{aligned}
    \dfrac{\delta \left( \mathcal{A}_I^{\dagger}\mathcal{D} \mathcal{A}_J\right)}{\delta \varphi^{\ast}_{v\sigma}(\mathbf{r})} &= \dfrac{\delta\left[\sum_{v',v''}\langle a_{J,v'\sigma}|\hat{P}_c^{\sigma}(\hat{H}^{\mathrm{QP}}_{\sigma}\delta_{v',v''} -\varepsilon_{v'v'',\sigma}^{\mathrm{QP}})|a_{I,v''\sigma}\rangle\right]}{\delta \varphi^{\ast}_{v\sigma}(\mathbf{r})} \\ 
    &\approx \dfrac{\delta\left[\sum_{v',v''}\langle a_{J,v'\sigma}|\hat{P}_c^{\sigma}(\hat{H}^{\mathrm{KS}}_{\sigma}\delta_{v',v''} -\langle\varphi_{v'\sigma}|H_{\sigma}^{\mathrm{KS}}|\varphi_{v''\sigma}\rangle)|a_{I,v''\sigma}\rangle\right]}{\delta \varphi^{\ast}_{v\sigma}(\mathbf{r})} \\ 
    &= \varphi_{v\sigma} (\mathbf{r}) \sum_{\sigma'} \int \mathrm{d} \mathbf{r'} f_{\mathrm{Hxc},\sigma\sigma'}^{\mathrm{loc}} (\mathbf{r,r'}) \Delta \rho_{IJ,\sigma'}^{(x)}(\mathbf{r'}) \\
    &- \alpha_{\mathrm{EXX}} \sum_{v'=1}^{N_{\mathrm{occ},\sigma}} a_{J,v'\sigma} (\mathbf{r}) \int \mathrm{d} \mathbf{r'} v_c (\mathbf{r,r'}) a^{\ast}_{I,v'\sigma} (\mathbf{r'}) \varphi_{v\sigma}(\mathbf{r'}) \\
    &+ \alpha_{\mathrm{EXX}} \sum_{v'=1}^{N_{\mathrm{occ},\sigma}} \sum_{v''=1}^{N_{\mathrm{occ},\sigma}} \varphi_{v''\sigma} (\mathbf{r}) \int \mathrm{d} \mathbf{r''}  a^{\ast}_{I,v'\sigma} (\mathbf{r''}) a_{J,v''\sigma} (\mathbf{r''}) \int \mathrm{d} \mathbf{r'} v_c(\mathbf{r}, \mathbf{r}') \varphi^{\ast}_{v'\sigma} (\mathbf{r'}) \varphi_{v\sigma} (\mathbf{r'}) \\
    &+ (I \leftrightarrow J) \,,
\end{aligned}
\end{equation}
where we make use of the scissor-operator approximation $\hat{H}^{\mathrm{QP}} \approx \hat{H}^{\mathrm{KS}} -\hat{P}_c^{\sigma}\Delta_{\mathrm{sci.}}$. Going beyond this approximation would require evaluating the derivatives of the frequency-dependent self-energy, $\delta [\hat{\Sigma}(\varepsilon^{\mathrm{QP}})] / \delta \langle\varphi|$, which we leave for future work. The derivatives of the second and third terms of Eq.~(\ref{eq:rhs_zvec_dIJ_SM}) in the BSE formulation, instead, read:
\begin{equation}
\begin{aligned}
    \dfrac{\delta \left( \mathcal{A}_I^{\dagger}\mathcal{K}^{\mathrm{1e}} \mathcal{A}_J\right)}{\delta \varphi^{\ast}_{v\sigma}(\mathbf{r})} 
    &= \int d\mathbf{r}'\, v_c(\mathbf{r},\mathbf{r}')\,\Delta\rho^{*}_{I}(\mathbf{r}')\,|a_{J,v\sigma}\rangle  \\
    &- \sum_{v'=1}^{N_{\mathrm{occ},\sigma}}\left[\int d\mathbf{r}'\, \varphi_{v'\sigma}^{*}(\mathbf{r}')\,\varphi_{v\sigma}(\mathbf{r}') \int d\mathbf{r}''\, v_c(\mathbf{r}',\mathbf{r}'')\,\Delta\rho_{I}(\mathbf{r}'')\right]|a_{J,v'\sigma}\rangle \\
    &+ (I \leftrightarrow J) \,,
\end{aligned}
\end{equation}
\begin{equation}
\begin{aligned}
    \dfrac{\delta\left(\mathcal{A}_I^{\dagger}\mathcal{K}^{\mathrm{1d}}\mathcal{A}_J\right)}{\delta \varphi^{\ast}_{v\sigma}(\mathbf{r})}
    &= \sum_{v'=1}^{N_{\mathrm{occ},\sigma}} \int d\mathbf{r}'\, W(\mathbf{r},\mathbf{r}')\, a_{I,v'\sigma}^{*}(\mathbf{r}')\, a_{J,v\sigma}(\mathbf{r}')\, \varphi_{v'\sigma}(\mathbf{r}) \\
    &- \sum_{v'=1}^{N_{\mathrm{occ},\sigma}} \left[ \int d\mathbf{r}' \sum_{v''=1}^{N_{\mathrm{occ},\sigma}} a_{I,v''\sigma}^{*}(\mathbf{r}')\, \varphi_{v\sigma}(\mathbf{r}') \int d\mathbf{r}''\, W(\mathbf{r}',\mathbf{r}'')\, \varphi_{v'\sigma}^{*}(\mathbf{r}'')\, \varphi_{v''\sigma}(\mathbf{r}'') \right] a_{J,v'\sigma}(\mathbf{r}) \\
    &+ (I \leftrightarrow J) \,,
\end{aligned}
\end{equation}
where to derive the latter expression we neglected the derivative of the screened Coulomb interaction $\delta W/\delta|\varphi\rangle\approx0$. 

\section{Expressions for the finite-difference formulations} 
\begin{figure}[!htb]
    \begin{minipage}[c]{1.0\linewidth}
    \centering
    \includegraphics[width=1.0\textwidth]{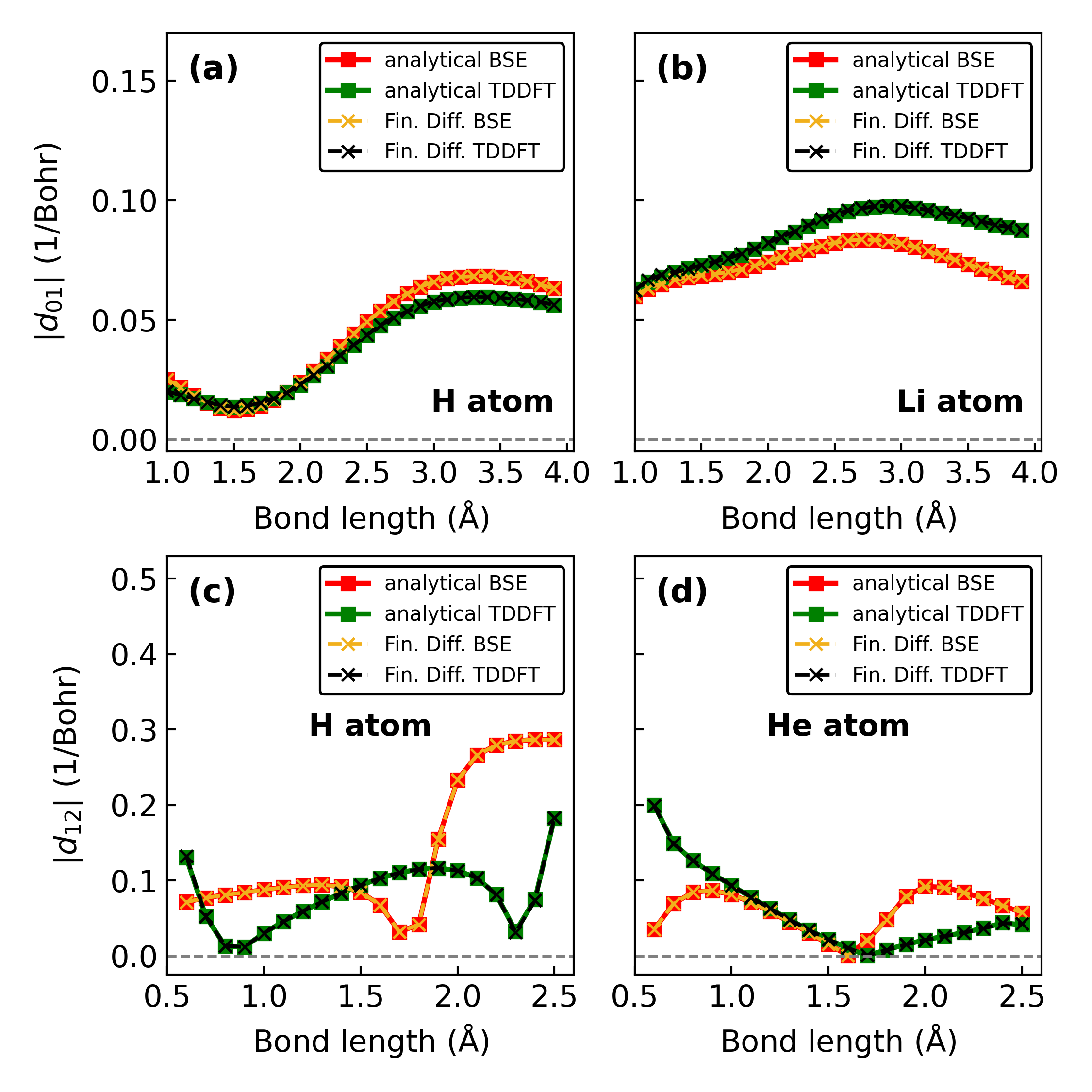}
    \end{minipage}
    \caption{Comparison between analytical and finite-difference (Fin. Diff.) values of the NAC vectors computed using TDDFT and $G_0W_0$-BSE as a function of bond length for the LiH and HeH$^+$ dimers. Panels \textbf{(a)} and \textbf{(b)} show the NAC vector $\mathbf{d}_{01}$ between the ground (${}^1\Sigma^+$) and first excited (${}^1\Sigma^+$) states of LiH, computed using the PBE functional, for the H and Li atoms, respectively. Panels \textbf{(c)} and \textbf{(d)} show the NAC vector $\mathbf{d}_{12}$ between the first and second ${}^1\Sigma^+$ excited states of HeH$^+$, computed using the PBE0 hybrid functional, for the H and He atoms, respectively. In both systems, the only nonzero components of the NAC vectors are those along the bond axis.}
    \label{fig:molecules_comparison}
\end{figure}

In this section, we show the expressions used to compute the finite-difference NAC vectors mentioned in the main text. These expressions are obtained by approximating, via finite differences with respect to the atomic displacements, the derivatives entering the definitions in Eqs.~(19) and (20) of the main text, which we rewrite here for convenience:
\begin{align}
    \label{eq:def_d0I_WEST_SM}
    \mathbf{d}_{0I} &= \sum_{v\sigma} \langle \varphi_{v\sigma}(\mathbf{R}_0)|\frac{\dd }{\dd \mathbf{R}}| a_{I,v\sigma}(\mathbf{R})\rangle  \,, \\
    \label{eq:def_dIJ_WEST_SM}
    \mathbf{d}_{IJ} &= \sum_{vv'\sigma} \langle a_{I,v\sigma}(\mathbf{R}_0)| \frac{\dd }{\dd \mathbf{R}} \big( |a_{J,v'\sigma}(\mathbf{R})\rangle\langle \varphi_{v'\sigma}(\mathbf{R})| \big) | \varphi_{v\sigma}(\mathbf{R}_0) \rangle \,.
\end{align}
For the NAC vector $\mathbf{d}_{0I}$ between ground and excited state it holds:
\begin{equation} 
\begin{aligned}
    d_{0I,A\alpha} = - \sum_{v\sigma} \frac{\langle \varphi_{v\sigma} (\mathbf{R}_0+\delta R_{A,\alpha}) | a_{I,v\sigma} (\mathbf{R}_0) \rangle - \langle \varphi_{v\sigma} (\mathbf{R}_0-\delta R_{A,\alpha}) | a_{I,v\sigma} (0) \rangle }{2\delta R_{A,\alpha}} + O(\delta R^2_{A,\alpha}),
\end{aligned}
\end{equation}
where we have exploited the relation $\mathbf{d}_{0I}=-\mathbf{d}_{I0}$. For the NAC vector $\mathbf{d}_{IJ}$ between two excited states we have:
\begin{equation}
\begin{aligned}
    d_{IJ,A\alpha} &= \sum_{v\sigma} \frac{\langle a_{I,v\sigma} (\mathbf{R}_0)| a_{J,v\sigma} (\mathbf{R}_0+\delta R_{A,\alpha}) \rangle - \langle a_{I,v\sigma} (\mathbf{R}_0)| a_{J,v\sigma} (\mathbf{R}_0-\delta R_{A,\alpha}) \rangle}{2\delta R_{A,\alpha}} \\
    & - \sum_{vv'\sigma} \langle a_{I,v\sigma} (\mathbf{R}_0) | a_{J,v'\sigma} (\mathbf{R}_0) \rangle \frac{\langle \varphi_{v'\sigma}(\mathbf{R}_0) | \varphi_{v\sigma} (\mathbf{R}_0+\delta R_{A,\alpha}) \rangle - \langle \varphi_{v'\sigma}(\mathbf{R}_0) | \varphi_{v\sigma} (\mathbf{R}_0-\delta R_{A,\alpha}) \rangle}{2\delta R_{A,\alpha}} + O(\delta R_{A,\alpha}^2)
    \end{aligned}
\end{equation} 
The expressions above clearly show that obtaining the $3\times N_\mathrm{at}$ components of the NAC vectors with the finite-differences approach requires more than $6\times N_\mathrm{at}$ electronic-structure calculations at different atomic geometry references, making the finite-differences approach unfavorable with respect to system size scaling. In Fig. \ref{fig:molecules_comparison} we show the internal consistency of our implementation by comparing the analytical NAC vectors obtained from the Lagrangian formulation with those obtained with the finite-differences approach for the two dimers LiH and HeH$^+$ introduced in the main text; we used the PBE functional for the former and the PBE0 for the latter. Consistent with the approximation $\delta W/\delta\langle\varphi|\approx 0$ used in the BSE implementation, the projective dielectric eigenpotentials (PDEPs) entering $W$ in Eq.~(\ref{eq:def_Wstat}) are computed only at the central geometry and reused to solve the BSE eigenvalue equation for both the forward and backward displaced geometries. 

\clearpage
\printbibliography